%% file: main.tex
\documentclass[sigconf]{acmart}
\usepackage{acmart-taps}

\usepackage{algorithm}
\usepackage{algorithmic}
\usepackage[nolist]{acronym}
\usepackage{colortbl}
\usepackage{multirow}
\usepackage{pifont}

\definecolor{lightgrey}{gray}{0.8}

\copyrightyear{2027}
\acmYear{2027}
\setcopyright{cc}
\setcctype{by}
\acmConference[ASIA CCS '27]{22nd ACM Asia Conference on Computer and Communications Security}{July 12--16, 2027}{Macau, Macao}
\acmBooktitle{22nd ACM Asia Conference on Computer and Communications Security (ASIA CCS '27), July 12--16, 2027, Macau, Macao}
\acmDOI{10.1145/3862624.3874187}
\acmISBN{979-8-4007-3103-7/2027/07}

\begin{document}

\input{acronym}

\title{LibSeeker: Compilation Unit-Aware Library Identification for Statically Linked Binaries}

\author{Marco D'Amico}
\email{marco.damico@polimi.it}
\affiliation{%
  \institution{Politecnico di Milano}
  \city{Milan}
  \country{Italy}
}

\author{Michele Carminati}
\email{michele.carminati@polimi.it}
\affiliation{%
  \institution{Politecnico di Milano}
  \city{Milan}
  \country{Italy}
}

\author{Stefano Zanero}
\email{stefano.zanero@polimi.it}
\affiliation{%
  \institution{Politecnico di Milano}
  \city{Milan}
  \country{Italy}
}

\author{Lorenzo Binosi}
\email{lorenzo.binosi@polimi.it}
\affiliation{%
  \institution{Politecnico di Milano}
  \city{Milan}
  \country{Italy}
}

\renewcommand{\shortauthors}{D'Amico et al.}

\begin{abstract}
Identifying third-party libraries in statically linked binaries is crucial for reverse engineering, vulnerability detection, and software supply chain security. Existing approaches typically operate at the function or basic block level, making them sensitive to compiler optimizations and code transformations. This paper presents LibSeeker, a library identification tool that operates at the granularity of \acfp{CU} and leverages the structural properties introduced by compilers and linkers during object file integration. Given a statically linked binary and candidate libraries, LibSeeker~uses a multi-stage pipeline to identify embedded libraries. First, it derives instruction-level embeddings from assembly code, processes the \acfp{CFG} of functions with a graph neural network to produce function embeddings, and compares them using cosine similarity. Finally, a novel \acs{CU}-level matching algorithm identifies \acsp{CU} and their corresponding libraries. To assess the robustness, generalizability, and scalability of LibSeeker, we evaluate it on a dataset of $1\,336$ statically linked binaries and more than 100 real-world libraries, compiled with multiple compilers and optimization levels. LibSeeker~achieves an F1-score of $0.79$, outperforming the baselines under the evaluated conditions. We further assess library version identification and cross-compiler recognition, demonstrating the robustness and scalability of \acs{CU}-level matching.
\end{abstract}




\maketitle

\input{sections/introduction}
\input{sections/background}
\input{sections/relatedworks}
\input{sections/motivation}

\input{sections/approach}
\input{sections/modeltraining}
\input{sections/experiments}
\input{sections/conclusion}

\bibliographystyle{ACM-Reference-Format}
\bibliography{references}

\appendix
\input{sections/appendices}

\end{document}

%% file: acronym.tex
\begin{acronym}
    \acro{CU}{Compilation Unit}
    \acro{cu}{compilation unit}
    \acro{CFG}{Control Flow Graph}
    \acro{cfg}{control flow graph}
    \acro{LTO}{Link Time Optimization}
    \acro{GNN}{Graph Neural Network}
    \acro{gnn}{graph neural network}
    \acro{TP}{True Positive}
    \acro{TN}{True Negative}
    \acro{FP}{False Positive}
    \acro{FN}{False Negative}
\end{acronym}

%% file: sections/introduction.tex
\section{Introduction}
Adopting third-party software components has made identifying reused libraries in binary programs a critical task for software security. Accurate library identification enables vulnerability assessment of deployed software, assists malware and firmware analysis, and helps determine the provenance of unknown binaries. However, when software is distributed only as compiled binaries, information about the original build process, source code, and imported dependencies is often unavailable. This is particularly challenging for statically linked binaries, where library code is merged directly into the executable and traditional metadata-based approaches cannot be applied. Binary similarity analysis has been extensively studied to identify shared code and reused components. Although source-level equivalence is theoretically undecidable~\cite{DBLP:journals/x/Turing37}, practical approaches rely on approximate representations and similarity metrics. This work focuses on recognizing reused third-party components, specifically libraries embedded within statically linked binaries. Existing library identification approaches have evolved from handcrafted signatures and feature-based methods~\cite{hexrays_flirt} to graph-based approaches that model program structure~\cite{DBLP:conf/dimva/Shirani0D17,DBLP:conf/ndss/DuanLWY20}, and more recently to neural representation learning methods. Approaches such as Gemini~\cite{DBLP:conf/ccs/XuLFYSS17}, Genius~\cite{DBLP:conf/ccs/FengZXCTY16}, Graph Matching Network~\cite{DBLP:conf/icml/LiGDVK19}, Asm2Vec~\cite{DBLP:conf/sp/DingFC19}, and PalmTree~\cite{DBLP:conf/ccs/LiQY21} learn semantic representations of binary functions from control-flow structures or raw assembly instructions, enabling similarity detection across different compilation settings. Despite these advances, existing library identification techniques predominantly operate at the function level. This granularity introduces challenges when analyzing statically linked binaries, where compiler transformations and optimization choices can significantly alter individual function representations. Changes in instruction selection, register allocation, and compiler-generated code can reduce the reliability of function-level matching, particularly for small functions that provide limited semantic context. As a result, identifying libraries through isolated functions can lead to unstable matches and increased false positives.

In this work, we introduce LibSeeker, a new library identification framework that departs from existing function-level similarity approaches by adopting \textbf{\acfp{CU}} as the primary granularity for identification. While prior techniques rely on isolated function representations, LibSeeker~exploits contextual information from groups of related functions within \acsp{CU} to achieve more robust identification of statically linked libraries, aligning with how compilers and linkers organize and incorporate code. By combining learned function representations with CU-level matching, LibSeeker~offers a new perspective for binary library identification across diverse compilation settings.

To evaluate LibSeeker, we address a fundamental limitation of previous research: the absence of publicly available and reproducible benchmarks for static library identification. Existing evaluations are often restricted to a small number of popular libraries or proprietary datasets, making comparisons difficult and limiting progress in the field. We therefore construct a comprehensive benchmark that includes statically compiled binaries and open-source libraries generated with different compilers and optimization settings. Our experimental campaign evaluates LibSeeker~from multiple perspectives, including comparison with existing approaches, the effectiveness of \acsp{CU} as an identification abstraction, scalability to large binaries and datasets, and robustness across library versions, compiler toolchains, and optimization configurations. LibSeeker~achieves an F1-score of $0.79$ for library identification, demonstrating that \acs{CU}-level matching provides a more reliable basis for recognizing imported libraries than existing function-oriented approaches. We further evaluate library version identification, a significantly more challenging task due to smaller semantic differences and compilation variability. Although performance decreases under this setting, the results demonstrate that \acs{CU}-based representations remain effective across diverse compilation environments.

In summary, the contributions are the following:
\begin{itemize}
    \item We introduce LibSeeker, to the best of our knowledge, the first approach to use \textbf{\acfp{CU}} as the primary granularity for identifying statically linked binary libraries. By combining function embeddings with \acs{CU}-level matching heuristics, LibSeeker~provides a more robust alternative to existing function-level approaches.
    \item We design and release a comprehensive benchmark for static library identification, comprising a large collection of statically compiled binaries and open-source libraries across multiple compilers and optimization settings. This benchmark addresses the lack of publicly available and reproducible evaluation environments for this problem.
    \item We perform an extensive empirical evaluation of library identification robustness, covering different optimization levels, library versions, and compiler toolchains. Our results demonstrate that \acs{CU}-based matching remains effective across diverse compilation scenarios and provides improved performance over the evaluated approaches.
\end{itemize}

%% file: sections/background.tex
\section{Background on Library Identification}
\label{sec:background}
Library identification determines which libraries a binary depends on, whether statically or dynamically. Dynamic dependencies are easy to identify because the binary contains metadata about them. In contrast, statically linked libraries are harder to detect, especially when symbols are stripped. The resulting binaries are larger, and functions become difficult to attribute, as they may originate from either the project’s source code or embedded library dependencies, often recursively. Moreover, library functions are not imported as stand-alone modules, but as bundles defined by the \acf{CU} to which they belong, thereby increasing the code base to analyze. In other words, library identification in statically linked binaries means correctly identifying function origins: either the source code itself or the library to which the function belongs. Previous works attempted to provide useful support; however, they suffered from significant limitations due to a function-to-function pattern-matching approach, which reduces flexibility (pattern matching is not fault-tolerant), and an increased search space for matches due to the high number of required comparisons. 

\subsection{Dynamic and Static Compilation}
\label{background:compilation}
Compilation is the process through which source code files are translated into an executable binary, carried out through a sequence of transformations performed by the compiler and linker. Software code bases are typically organized into separate source files to improve maintainability and streamline development, enabling a clear, logical division of functionality. All these source files are ultimately merged into a single executable during compilation, which inherits all external dependencies. When dealing with libraries, these source files are referred to as \textbf{\aclp{CU}}. With the~\verb|dynamic| compilation flag, external dependencies are linked as shared libraries (\verb|.so|). At runtime, the loader reads the binary’s headers and maps these libraries into separate memory pages within the process. The linker stores references to these shared objects, enabling dynamic symbol resolution during execution. Although only some functions are used, entire shared libraries are loaded into memory. As a result, the compiled binary remains small, containing only its own code and minimal overhead for resolving external symbols at runtime. With the~\verb|static| compilation flag, source files are compiled as usual, but symbol resolution occurs at link time rather than runtime. The linker is given all required static libraries (\verb|.a|), which are archives of object files. Instead of merging everything into a single unit, the linker selectively extracts only the necessary \aclp{cu} to solve undefined symbols. The result is a single, self-contained binary with no external dependencies. At runtime, the loader only needs to load this executable because all symbols are already resolved. However, the binary is significantly larger because it includes both the program’s code and the required portions of external libraries, making static analysis more complex due to the increased code size. We can conclude that, given \textbf{how compilers and linkers work, the smallest, indivisible unit for imported static libraries is the \acl{CU}}. During the compilation stage, either a \acs{CU} resolves at least one symbol, forcing it to be imported as a whole, or it is ignored, since it is not relevant to the current executable. A final consideration concerns \acf{LTO}, an aggressive optimization technique that fundamentally alters the binary compilation pipeline. Rather than compiling source files directly into native object files, \acs{LTO} translates them into an intermediate bitcode representation, enabling optimization across \acsp{CU} when the linker merges them into a single, highly optimized binary. This process structurally transforms the resulting executable in ways that are qualitatively different from the standard compilation model assumed throughout this work, potentially distorting or eliminating the artifacts, symbol boundaries, and code layout that reverse-engineering tools rely on. As such, \acs{LTO} constitutes a distinct research problem that falls outside the scope of this paper.

\subsection{Machine Learning for Binary Analysis} 
With the rise of machine learning models, binary analysis has reached a new frontier, no longer limited to manual static (or dynamic) analysis. More scalable techniques have been developed and adapted for specific binary-only analysis to capture as much information as possible while condensing it into efficient, compact notation, enabling automated comparison and classification. While the underlying theory is presented in Appendix~\ref{apx:ml_theory}, here we explain how these models have been adapted for binary analysis tasks.

\par\vskip 2pt\noindent\textbf{Word Embeddings.} 
Assembly language is a low-level programming language that is a symbolic representation of machine code. Since it is more human-friendly, it is easier to reverse-engineer when the source code is unavailable. With a similar approach to natural language~\cite{DBLP:conf/nips/MikolovSCCD13}, it can capture semantic and syntactic relationships among assembly instructions (analogous to words and sentences for natural language). Each assembly instruction has one or more operands, and relationships among them are both syntactic, based on instruction order, and semantic, based on their effect on execution flow. For instance, two instructions may be far apart in memory yet execute consecutively due to a jump in the \acs{CFG}. With respect to natural language processing, other than the semantic meaning of instructions, it is important to consider the syntactic relationships among \textit{words}, i.e., instructions. With proper adaptations of BERT~\cite{DBLP:conf/naacl/DevlinCLT19} or Word2Vec~\cite{DBLP:journals/corr/abs-1301-3781} and specific training and fine-tuning, it is possible to adapt neural network models to cope with assembly instructions and their structure, thereby generating meaningful embeddings. The extent to which such embeddings refer can vary, depending on the model and the final scope: they can refer to single instructions, basic blocks, or even entire functions. Asm2Vec~\cite{DBLP:conf/sp/DingFC19} (Word2Vec-based model) and PalmTree~\cite{DBLP:conf/ccs/LiQY21} (BERT-based model) represent the current state of the art, and they are largely used to build useful compact representations of assembly instructions, used for tasks such as binary diffing or code similarity.

\par\vskip 2pt\noindent\textbf{Graph Neural Network.}
Given a function, the syntactic meaning of assembly instructions can be represented by means of a \acl{CFG}, which compactly embeds all the possible execution traces. Yet, even assuming the \acs{CFG} could be reconstructed perfectly, comparing two graphs to assess whether two functions are identical remains a very complex task. The graph isomorphism technique has been applied since its introduction in $2004$ with BinDiff~\cite{DBLP:conf/dimva/Flake04}, but it is not capable of fully capturing all the possibilities that can be generated by compilers: different tools and compilation flags can lead to deeply different structures despite the same source code. Recent works have shifted the focus to adapting machine learning techniques to graph-structured data. The goal is to characterize each node with the semantic information of the assembly instructions it contains and combine this information with the syntactic information of functions, thereby resembling the structure of the reconstructed \acs{CFG}. Considering the current literature, several studies were developed: CFG2Vec~\cite{DBLP:conf/icse/YuAWKEF23}, which has been inspired by the methodology of Word2Vec~\cite{DBLP:journals/nle/Church17}; Genius~\cite{DBLP:conf/ccs/FengZXCTY16}, which is a bug search engine that leverages converting \acs{CFG} to high-level numeric feature vectors. Other works, such as Gemini~\cite{DBLP:conf/ccs/XuLFYSS17} and Graph Matching Network~\cite{DBLP:conf/icml/LiGDVK19}, proposed a \acf{GNN}~\cite{DBLP:journals/corr/abs-1901-00596} structured as a Siamese Architecture~\cite{DBLP:books/sp/21/Chicco21}. By processing input pairs through the same network and evaluating the resulting embedding distance, this design generates compact, structural, and semantic graph representations that are ideal for code similarity analysis.

%% file: sections/relatedworks.tex
\section{Related Work}
\label{sec:related}
Binary diffing has been widely studied for comparing code fragments without access to the source code. A classic approach is FLIRT~\cite{hexrays_flirt}, a commercial plugin for IDA Pro~\cite{hexrays_idapro}, which identifies library functions using their first bytes as a signature. While fast, it is brittle: small changes in those bytes cause \acsp{FN}, and shared prologues lead to collisions, making it unreliable, as acknowledged by the developers in the plugin's documentation. Subsequent works aim to improve robustness. BinShape~\cite{DBLP:conf/dimva/Shirani0D17} extracts richer function signatures using static analysis, combining statistical, instruction-level, and \acs{CFG}-based features. However, it still operates at the function level, ignoring how static libraries are linked as \aclp{CU}, thus missing higher-level structural information. Deep learning approaches further enhance representation. DeepBinDiff~\cite{DBLP:conf/ndss/DuanLWY20} learns code embeddings by combining instruction semantics with \acs{CFG} context, but operates at basic block granularity. This increases flexibility but reduces efficiency, since post-analysis aggregation for function matching and, consequently, library matching, results in a significant drop in performance and reduced precision. Despite this, it is widely regarded as a de facto baseline for learning-based binary diffing in the research literature. More recent works integrate neural networks with static features. LibDB~\cite{DBLP:conf/msr/TangWZHLZ22} augments \acsp{CFG} with manually extracted features and applies Gemini~\cite{DBLP:conf/ccs/XuLFYSS17} to obtain function embeddings. Similarly, MANTILLA~\cite{DBLP:journals/fgcs/CarrilloMondejarR25} uses statically extracted features with a KNN-based classifier for library identification. Finally, BinCoFer~\cite{DBLP:journals/jss/ZouZZWSF25} combines syntactic features with semantic representations derived from jTrans~\cite{DBLP:conf/issta/WangQKZG0ZZ22}, enabling feature extraction that captures complementary structural and semantic information. However, static feature extraction strategies are inherently limited and may fail to capture deeper semantic and contextual information. Recent works have further explored binary similarity and third-party library identification. HermesSim~\cite{DBLP:conf/uss/HeLW0G0JWX24} employs semantics-oriented graph representations for binary function similarity, while BINEnhance~\cite{DBLP:conf/ndss/Wang0ZLDYQ25} exploits inter-function relationships to enrich function representations with contextual information. Other approaches, including BinaryAI~\cite{DBLP:conf/icse/JiangAH0NWZ24}, BinDeep~\cite{DBLP:conf/trustcom/AlrabaeeCQK21}, and DeRed~\cite{DBLP:journals/compsec/ChangYDMWWCFY26}, address third-party library detection and related code-reuse identification problems using different matching strategies. More recently, BLADE~\cite{10.1145/3832125} proposed evidence-based third-party library detection, combining candidate retrieval with additional evidence verification. Although relevant, these approaches differ from LibSeeker~in their objectives, granularity, or detection methodology. Finally, inlined function identification has been addressed by BINO~\cite{DBLP:journals/compsec/BinosiPCZ23}, which leverages fingerprinting to detect inlined C++ methods at the basic-block level, and Highliner~\cite{dall2025highliner}, which refines BINO's results with NLP-based techniques at the instruction level.

\subsection{LibSeeker~Positioning}

\begin{table*}[t]
\centering
\caption{Library identification and function similarity comparison for feature extraction, comparison strategy, matching granularity, evaluation coverage, and reproducibility. \checkmark: full support; \textcolor{gray}{\ding{108}}: partial support; --: absent or outside scope; ?: unreported.}

\label{tab:comparison}
\resizebox{\textwidth}{!}{%
\begin{tabular}{lcccccccccccccccc}
    \toprule
    & \multicolumn{2}{c}{\textbf{Feature Extraction}}
    & \multicolumn{3}{c}{\textbf{Comparison}}
    & \multicolumn{3}{c}{\textbf{Matching Granularity}}
    & \multicolumn{5}{c}{\textbf{Practical Coverage}}
    & \multicolumn{3}{c}{\textbf{Reproducibility}} \\
    \cmidrule(lr){2-3}
    \cmidrule(lr){4-6}
    \cmidrule(lr){7-9}
    \cmidrule(lr){10-14}
    \cmidrule(l){15-17}
    \textbf{Method}
    & \textbf{Static}
    & \textbf{Manual Feat.}
    & \textbf{Pattern}
    & \textbf{Ad Hoc}
    & \textbf{ML/GNN}
    & \textbf{Function}
    & \textbf{CU}
    & \textbf{Library}
    & \textbf{Opt. Levels}
    & \textbf{Cross-Compiler}
    & \textbf{Versions}
    & \textbf{Non-libc}
    & \textbf{Scalability}
    & \textbf{Code}
    & \textbf{Data}
    & \textbf{Runnable} \\
    \midrule
    FLIRT~\cite{hexrays_flirt}
    & \checkmark & -- & \checkmark & -- & --
    & \checkmark & -- & --
    & ? & ? & ? & \checkmark & \checkmark
    & -- & -- & \checkmark \\

    BSim~\cite{ghidra_bsim}
    & \checkmark & \checkmark & -- & \checkmark & --
    & \checkmark & -- & \textcolor{gray}{\ding{108}}
    & ? & \checkmark & ? & \checkmark & \checkmark
    & \checkmark & -- & \checkmark \\

    BinShape~\cite{DBLP:conf/dimva/Shirani0D17}
    & \checkmark & \checkmark & -- & \checkmark & \textcolor{gray}{\ding{108}}
    & \checkmark & -- & --
    & \checkmark & \checkmark & \textcolor{gray}{\ding{108}} & \checkmark & \checkmark
    & -- & -- & -- \\

    LibDB~\cite{DBLP:conf/msr/TangWZHLZ22}
    & \checkmark & \checkmark & -- & \textcolor{gray}{\ding{108}} & \checkmark
    & \checkmark & -- & \checkmark
    & \textcolor{gray}{\ding{108}} & \textcolor{gray}{\ding{108}} & \checkmark & \checkmark & \checkmark
    & \checkmark & \checkmark & -- \\

    MANTILLA~\cite{DBLP:journals/fgcs/CarrilloMondejarR25}
    & \checkmark & \checkmark & -- & -- & \checkmark
    & \textcolor{gray}{\ding{108}} & -- & \checkmark
    & \checkmark & \textcolor{gray}{\ding{108}} & -- & -- & \textcolor{gray}{\ding{108}}
    & \checkmark & \checkmark & \checkmark \\

    BinCoFer~\cite{DBLP:journals/jss/ZouZZWSF25}
    & \checkmark & \textcolor{gray}{\ding{108}} & -- & \checkmark & \checkmark
    & \checkmark & -- & --
    & \textcolor{gray}{\ding{108}} & ? & ? & \checkmark & \checkmark
    & \textcolor{gray}{\ding{108}} & \textcolor{gray}{\ding{108}} & \textcolor{gray}{\ding{108}} \\

    HermesSim~\cite{DBLP:conf/uss/HeLW0G0JWX24}
    & \checkmark & -- & -- & -- & \checkmark
    & \checkmark & -- & --
    & \checkmark & \checkmark & ? & \checkmark & \checkmark
    & \checkmark & \checkmark & ? \\

    BinEnhance~\cite{DBLP:conf/ndss/Wang0ZLDYQ25}
    & \checkmark & \textcolor{gray}{\ding{108}} & -- & \checkmark & \checkmark
    & \checkmark & -- & --
    & \checkmark & ? & ? & \checkmark & \checkmark
    & \checkmark & \checkmark & ? \\
    \arrayrulecolor{lightgray}
    \midrule
    \arrayrulecolor{black}
    \textbf{LibSeeker} [Ours]
    & \checkmark & -- & -- & \checkmark & \checkmark
    & -- & \checkmark & --
    & \checkmark & \checkmark & \checkmark & \checkmark & \checkmark
    & \checkmark & \checkmark & \checkmark \\
    \bottomrule
\end{tabular}%
}
\end{table*}

Given the limited availability of artifacts and standardized benchmarks for prior library identification approaches, we perform a qualitative comparison to complement our empirical evaluation. As shown in Table~\ref{tab:comparison}, we categorize existing approaches according to the main components of the library identification pipeline and the factors that influence their practical applicability. We analyze five dimensions: feature extraction, comparison strategy, matching granularity, practical coverage, and reproducibility. The first three dimensions characterize the core design choices of each approach, while the latter two assess the conditions supported or evaluated by existing methods and the extent to which they can be reproduced.

\par\vskip 2pt\noindent\textbf{Feature Extraction.} Feature extraction encompasses the program analyses used to recover relevant information from binaries. As shown in Table~\ref{tab:comparison}, all approaches rely on static analysis to extract program artifacts such as functions, \acfp{CFG}, or instruction sequences. The main differences lie in the amount and type of information considered, ranging from simple structural information (e.g., \acsp{CFG}) to richer program properties (e.g., complexity metrics). Some approaches~\cite{DBLP:conf/dimva/Shirani0D17, DBLP:journals/jss/ZouZZWSF25} additionally apply preprocessing steps to improve efficiency and scalability, at the expense of the amount of retained information.

\par\vskip 2pt\noindent\textbf{Comparison.} Comparison defines how extracted information is represented and matched against candidate libraries. Existing approaches can be broadly categorized into pattern matching, ad hoc algorithms, and learning-based techniques. Pattern-based approaches, such as FLIRT, provide efficient matching but are sensitive to compiler-induced variations. Other systems rely primarily on handcrafted algorithms and heuristics, as in BinShape, which complements them with a learned component, or combine specialized matching procedures with learned representations, as in BinCoFer, which deploys jTrans~\cite{DBLP:conf/issta/WangQKZG0ZZ22}. More recent approaches leverage machine learning techniques, including function and assembly embeddings, to automatically capture discriminative syntactic and semantic information, sometimes refined by dedicated algorithms such as LibDB's call-graph filtering. LibSeeker~follows this direction by leveraging learned assembly and function embeddings, combined with \acs{CU}-level matching, to identify libraries using semantic similarity rather than manually engineered features.

\par\vskip 2pt\noindent\textbf{Level of Granularity.} The granularity at which matching is performed strongly influences identification accuracy. Most prior approaches perform matching at the function level and aggregate the outcome into a library-level decision. Function-level approaches are more susceptible to compiler transformations and limited semantic context, while library-level approaches must cope with the fact that static linking typically imports only a subset of a library. LibSeeker~addresses these limitations by adopting \acsp{CU} as an intermediate granularity, naturally reflecting how compilers and linkers organize and incorporate code into binaries while providing richer contextual information than individual functions. Unlike BINEnhance~\cite{DBLP:conf/ndss/Wang0ZLDYQ25}, which uses context to improve function similarity, and LibDB~\cite{DBLP:conf/msr/TangWZHLZ22}, which relies on inter-procedural call graphs, LibSeeker~aggregates function-level evidence by \acs{CU}, exploiting compilation and linking structure through \acs{CU} boundaries and function locality, without requiring call-graph reconstruction.

\par\vskip 2pt\noindent\textbf{Practical Coverage.} Broad practical coverage is essential for assessing applicability in realistic compilation scenarios. As shown in Table~\ref{tab:comparison}, prior approaches often provide only partial support or evaluation of relevant factors, such as optimization levels, compiler toolchains, library versions, or scalability, and, in several cases, do not report them at all. In contrast, LibSeeker~provides comprehensive coverage across these dimensions, including multiple optimization levels, compiler toolchains, library versions, non-libc libraries, and large-scale datasets.

\par\vskip 2pt\noindent\textbf{Reproducibility.} Reproducibility remains a challenge in this research area: implementations, datasets, and complete evaluation artifacts are not always publicly accessible, and even when they are released, they are often incomplete or not directly executable. To facilitate independent validation and future research, LibSeeker~is released together with the benchmark, trained models, source code, and complete evaluation pipeline, enabling researchers to reproduce our results and directly compare future approaches. Thus, experimental comparison is limited by tool availability and applicability. HermesSim~\cite{DBLP:conf/uss/HeLW0G0JWX24} and BINEnhance~\cite{DBLP:conf/ndss/Wang0ZLDYQ25} target function similarity, requiring additional aggregation strategies for library identification that could bias comparisons. BinaryAI~\cite{DBLP:conf/icse/JiangAH0NWZ24} requires a commercial subscription and lacks public evaluation artifacts, BinDeep~\cite{DBLP:conf/trustcom/AlrabaeeCQK21} provides no reproducible implementation, and DeRed's~\cite{DBLP:journals/compsec/ChangYDMWWCFY26} artifact lacks the trained model and configuration files. We discuss these approaches qualitatively rather than introducing potentially biased adaptations. The recent large-scale benchmark~\cite{DBLP:journals/pacmse/LiuXLWQLXXL26} targets dynamically linked ELFs, precluding direct comparison with our statically linked executables, while BLADE~\cite{10.1145/3832125} adopts a complementary evidence-verification approach rather than \acs{CU}-level matching.

%% file: sections/motivation.tex
\section{Problem Statement and Motivation}
\label{sec:motivation}
Binary-only code analysis is a key activity for many software security tasks, such as reverse engineering~\cite{DBLP:conf/sigsoft/ChandramohanXXL16,DBLP:conf/ccs/FengZXCTY16,DBLP:conf/iwpc/HuZLG17,DBLP:conf/ndss/LiZXO0WDZ18,DBLP:conf/sp/Shoshitaishvili16}, vulnerability discovery~\cite{DBLP:conf/pldi/DavidPY16,DBLP:conf/pldi/DavidY14,DBLP:conf/ndss/EschweilerYG16,DBLP:conf/sp/PewnyGGRH15,DBLP:conf/sp/VeenGCPCRBHAG16,DBLP:conf/acsac/CovaFBV06}, and malware analysis~\cite{DBLP:journals/di/AlrabaeeSWD15,DBLP:journals/di/Alrabaee0D16,DBLP:conf/dimva/Flake04,DBLP:journals/di/FarhadiFFCPD15,DBLP:conf/ccs/HuangYD17}. Despite decades of research, it remains an open problem: automated tools and machine learning approaches achieve notable results~\cite{DBLP:conf/ccs/LiQY21,DBLP:journals/compsec/BinosiPCZ23,DBLP:conf/sp/DingFC19}, but their performance degrades significantly under aggressive compiler optimizations and function inlining~\cite{DBLP:conf/pldi/RenHMLL21,DBLP:conf/uss/MarcelliGUFMB22}. The recent adoption of large language models (LLMs) for binary analysis tasks, such as code similarity, summarization, and function name or type recovery~\cite{DBLP:conf/icsm/ShangCCZHYLZY24,DBLP:journals/corr/abs-2312-09601,DBLP:conf/ijcai/ShangCCWHL0Y25}, has shown promising results, but empirical studies consistently report substantial limitations on stripped or highly optimized binaries, indicating that their effectiveness for reliable function identification is still far from satisfactory. Within this broader context, library identification provides valuable support for downstream analysis tasks by recovering an executable's external dependencies and determining which portions of a statically linked binary originate from third-party libraries. This information benefits several activities. For example, it improves reverse engineering by enabling analysts to focus on application-specific code rather than repeatedly examining common library implementations. It also strengthens software security assessments by enabling analysts to detect vulnerable components when they recover a specific library version with known security issues. At the same time, it isolates non-vulnerable library code, allowing vulnerability analysis to focus on application-specific regions of the binary. More formally, library identification can be viewed as a community detection problem: given a set of binary functions, the goal is to identify coherent subsets corresponding to \acsp{CU} and use them to determine which libraries are embedded in the binary. Solving this problem in a binary-only setting is challenging because compilation removes explicit function origins. Existing approaches combine static analysis and machine learning to recover discriminative information~\cite{DBLP:conf/msr/TangWZHLZ22, DBLP:journals/fgcs/CarrilloMondejarR25, DBLP:journals/jss/ZouZZWSF25}, but they remain constrained by function-level matching. However, this granularity does not reflect how static linking actually incorporates code into binaries: functions are linked together as part of their original \acsp{CU}. We therefore argue that the \acs{CU}, rather than the individual function, is the natural abstraction for library identification. Based on this observation, LibSeeker~performs matching at the \acs{CU} level, exploiting structural information preserved during compilation to achieve more robust library identification. This approach, however, relies on sufficient preservation of \acs{CU}-level structure after compilation. Specifically, LibSeeker~assumes that functions belonging to the same \acs{CU} remain contiguous, their relative ordering is preserved, and they are not substantially altered through inlining. Furthermore, we do not consider binaries generated with \acs{LTO} because they may disrupt \acs{CU} boundaries. These define the operational scope of LibSeeker~as discussed in Section~\ref{sec:conclusion}. While extensive research has explored the critical security risks of third-party code reuse within the Android ecosystem, this threat model applies equally to other OSes, which remain significantly under-explored in the literature.

\aptLtoX{\begin{requirement}
\textbf{Research Goal.}
This paper aims to enable reliable identification of static libraries embedded in statically linked binaries, despite the variability introduced by different compilers, optimization settings, and library versions. To this end, we aim to move beyond function-level identification by exploiting the structural properties preserved during static linking and identifying libraries at the \ac{CU} level, which better reflects how code is incorporated into final executables. This perspective enables more robust library recognition by considering groups of functions that are compiled and linked together, rather than relying on isolated function matches that may be unstable across compilation scenarios.
\end{requirement}
}{\par\noindent
\hbox{%
  {\color{black}\vrule width 1mm}%
  \colorbox{gray!10}{%
    \begin{minipage}{\dimexpr\linewidth-1mm-2\fboxsep\relax}%
\par\vskip 2pt\noindent\textbf{Research Goal.}
This paper aims to enable reliable identification of static libraries embedded in statically linked binaries, despite the variability introduced by different compilers, optimization settings, and library versions. To this end, we aim to move beyond function-level identification by exploiting the structural properties preserved during static linking and identifying libraries at the \ac{CU} level, which better reflects how code is incorporated into final executables. This perspective enables more robust library recognition by considering groups of functions that are compiled and linked together, rather than relying on isolated function matches that may be unstable across compilation scenarios.
    \end{minipage}%
  }%
}%
\par}

%% file: sections/approach.tex
\section{LibSeeker}
\label{sec:approach}
\begin{figure*}[t]
    \centering
    \includegraphics[width=0.7\textwidth]{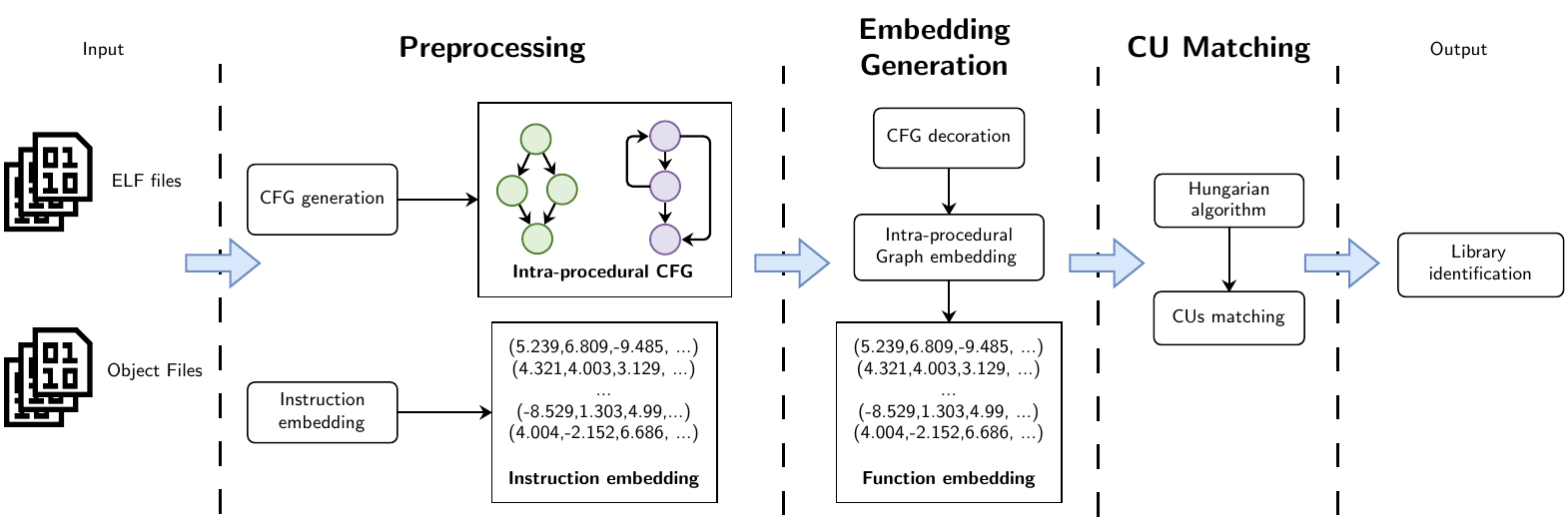}
    \Description{A block diagram illustrating the system architecture for binary-to-library matching, showing the flow of inputs through processing stages to a final matched or unmatched classification.}
    \caption{The pipeline for binary-to-library matching. Inputs are processed into a final matched or unmatched classification.}
    \label{fig:arch}
\end{figure*}

The novelty of LibSeeker~lies in performing library identification at the \acs{CU} level, rather than at the function or basic-block level adopted by prior works. This granularity reflects how static libraries are compiled and linked, providing a more stable abstraction that preserves contextual information. By aggregating function similarities according to their organization into \acsp{CU}, LibSeeker~avoids relying on isolated function matches or reconstructed inter-procedural relationships. LibSeeker~consists of three main stages, illustrated in Figure~\ref{fig:arch}. First, \textit{Preprocessing} extracts functions and \acsp{CFG} from binaries and decomposes candidate libraries into their original \acsp{CU}. Second, \textit{Embedding Generation} learns function representations by combining instruction semantics with \acs{CFG} structure. Finally, \textit{\acs{CU} Matching} aggregates function similarities to determine whether candidate \acsp{CU} are present in the target binary, enabling library identification at the granularity of static compilation.

\par\vskip 2pt\noindent\textbf{Preprocessing.}
The first stage normalizes the inputs and extracts function-level representations. Static libraries are decomposed into their original \acsp{CU}, treated as the atomic units of comparison, while target binaries are analyzed at the function level. Both binaries and library-derived units then undergo the same preprocessing pipeline: ELF and object files are properly analyzed and disassembled (in our case, we use angr~\cite{DBLP:conf/sp/Shoshitaishvili16}), function boundaries are recovered, and intra-procedural \acsp{CFG} are reconstructed. For each function, we construct its \acf{CFG} and derive a set of structural and semantic features. We consider only intra-procedural \acsp{CFG}, removing inter-procedural edges to focus on the structure and semantics of functions as standalone entities. These graphs embed the relevant structural information to generate meaningful function embeddings, which are used to measure distances and, by extension, similarities between data points in the reconstructed high-dimensional space. Alongside the structural information encoded by \acsp{CFG}, the semantic properties of a function are captured by its assembly instructions, which define the executed operations and provide discriminative signals for binary similarity analysis. Extracting such information from low-level representations has been a central objective of prior static and dynamic analysis techniques. While early approaches relied on manually engineered features~\cite{DBLP:conf/dimva/Shirani0D17, DBLP:conf/ndss/EschweilerYG16}, Li et al.~\cite{DBLP:conf/ccs/LiQY21} demonstrated that learned representations from fine-tuned language models can yield more effective and scalable function embeddings. Following this methodology, we leverage the pretrained PalmTree model to generate $128$-dimensional instruction-level embeddings. The output is a standardized collection of function-level representations, each annotated with its corresponding \acs{CFG} and feature set. This provides the foundation for subsequent stages to generate meaningful function embeddings.

\par\vskip 2pt\noindent\textbf{Embedding Generation.}
The goal is to combine instruction-level semantics with control-flow structure. To this end, LibSeeker~adopts a \acs{GNN} that aggregates the previously extracted information into a function-level representation. Since \acsp{CFG} require node attributes, each node is characterized while preserving locality and dependencies among instructions. Following Li et al.~\cite{DBLP:conf/ccs/LiQY21}, we initially consider instruction-level average pooling as an aggregation strategy. However, applying this operation over entire functions may obscure instruction locality and produce overly similar representations across different functions. Therefore, we restrict the aggregation to basic blocks, where these effects are mitigated while preserving the structural information encoded by the \acs{CFG}. Each basic block is represented by the average of its instruction embeddings and used as a node attribute in the graph embedding stage. We then generate function embeddings using a Gemini-based \acs{GNN}~\cite{DBLP:conf/ccs/XuLFYSS17} with a Siamese architecture~\cite{DBLP:books/sp/21/Chicco21} that operates on the resulting attributed \acsp{CFG}. Unlike manually engineered feature approaches, which require domain-specific knowledge and careful tuning to identify relevant binary characteristics, our method relies on learned representations that automatically capture semantic and structural patterns. This enables scalable function similarity analysis while improving robustness across compilers and optimization levels.

\par\vskip 2pt\noindent\textbf{CU Matching.} We leverage function embeddings to identify if a \acs{CU} was imported into a binary. Assuming all functions and \acsp{cu} analyzed, we identify the best function pair across \acsp{CU} and the target binary. This pair is the input for the matching algorithm. To define the \textit{best} pair, LibSeeker~leverages cosine similarity~\cite{zaki2020data} as its similarity measure, since, as the work of Peng et al.~\cite{DBLP:journals/corr/abs-2401-00422} proves, high-dimensional spaces suffer from the curse of dimensionality. Cosine similarity is robust to high-dimensional embeddings, whereas other distance metrics tend to lose discriminatory power, resulting in equally distant data points. Formally, we define the similarity score of the pair (\textit{f\_i}, \textit{f\_j}) according to $\text{sim\_score}(f_i,f_j) = (\text{cos\_sim}(f_i,f_j) + 1) / 2$, where $\text{cos\_sim}(f_i,f_j) \in [-1,1]$. The remapping transforms the original cosine similarity into a normalized score in the range $[0,1]$, enabling direct comparison across function pairs. As discussed in Section~\ref{background:compilation}, static linking incorporates \acsp{CU} as indivisible entities rather than isolated functions. Therefore, LibSeeker~aims to determine whether an entire candidate \acs{CU} is present in the target binary, requiring that the majority of its constituent functions match consistently. The search proceeds in three steps. First, we compute a similarity matrix between the functions of the candidate \acs{CU} and those extracted from the target binary. Second, we identify the \textit{anchor} function, i.e., the function pair achieving the highest similarity score. The position of this anchor in the target binary defines the center of candidate sliding windows of size $N$, where $N$ is the number of functions in the candidate \acs{CU}. These windows represent all the possible alignments of the imported \acs{CU}. For each candidate window, we apply the Hungarian algorithm~\cite{DBLP:books/daglib/p/Kuhn10} to maximize the total function-level similarity and obtain the optimal correspondence between the \acs{CU} functions and those in the target binary. The window with the highest aggregate similarity is selected as the best alignment. Finally, the average similarity of the optimal alignment is compared against a predefined threshold to determine whether the \acs{CU} is present in the binary. The complete pseudocode of the matching algorithm is provided in Appendix~\ref{apx:alg_details}. 

To reduce false matches caused by small functions and compiler-generated code, we introduce two additional hyperparameters: \verb|min_size_cu|, which discards \acsp{CU} with an insufficient number of functions, and \verb|min_cu_lib|, which requires a minimum number of matched \acsp{CU} before declaring a library dependency. The first threshold mitigates similarities in function prologues and epilogues driven by compiler conventions; the second improves identification precision by requiring consistent evidence across multiple \acsp{CU}. 

%% file: sections/modeltraining.tex
\section{Function Embedding Evaluation}
\label{sec:emb_gen_val}

Before delving into a more in-depth evaluation of LibSeeker~as a framework, we assess our approach's ability to generate embeddings for each function. As described in Section~\ref{sec:approach}, we reimplement the \acl{gnn} used for function embedding, taking inspiration from Gemini~\cite{DBLP:conf/ccs/XuLFYSS17}; thus, it is crucial to prove the correctness of our own implementation and prove that it is coherent with the findings of the original work.

\par\vskip 2pt\noindent\textbf{Dataset Description.} 
With respect to the approach proposed in PalmTree~\cite{DBLP:conf/ccs/LiQY21}, we do not use the same dataset. The one used in the paper was not large enough to train the entire \acs{GNN}, given the very high number of internal parameters, nor varied enough to capture different executable scopes and behaviors. Instead, we compile three different versions of the three well-known packages binutils~\cite{objdump}, diffutils~\cite{diffutils}, and findutils~\cite{findutils}, for a total of nine project versions (binutils-2.36, binutils-2.40, binutils-2.44, diffutils-3.10, diffutils-3.11, diffutils-3.8, findutils-4.10.0, findutils-4.8.0, findutils-4.9.0). We choose two different compilers, GCC and Clang, and use three versions of each (GCC-12, GCC-13, and GCC-14; Clang-17, Clang-18, and Clang-19).  We compile the projects using six optimization levels (-O0, -O1, -O2, -O3, -Os, and -Ofast), each in both PIE and non-PIE modes. We do not use static linking at this stage because it is not relevant to training the GNN. This process produces $74$ executables, each compiled into $72$ variants representing unique combinations of compiler version, optimization level, and PIE setting, for a total of $5\,328$ unique binaries. The goal of such a dataset is to cover as many different cases as possible across \acsp{CFG} and instructions, which resembles the variety of machine-code structures found in the wild. This enables our network to generalize to new, unseen data seamlessly, resulting in good performance. Yet, we cannot use all the functions from each binary, as this would result in an overly large dataset, making it infeasible to use. Therefore, to achieve a good trade-off between usability and a representative dataset, we select $50$ executables at random from the $74$ unique ones, and extract $40$ distinct combinations of compiler version, optimization flag, and PIE/NO-PIE flag. For each of these binary groups, we extract a set of functions common across all variants, selecting them based on the number of basic blocks per function. We identify five groups, varying in the number of basic blocks: very small, with $0$ to $6$ blocks; small, with $7$ to $24$ blocks; medium, with $25$ to $74$ blocks; medium-large, with $75$ to $149$ blocks; and large, with $150$ or more blocks. Stratifying function sizes helps avoid overfitting to specific function structures while keeping the dataset balanced. It is worth noting that as the number of basic blocks per function increases, such class discrimination becomes less relevant. We process $100\,000$ functions, defining a positive pair as two functions from the same executable across different variants (i.e., identical source code but different compilation pipelines), and a negative pair as functions originating from different source code. To obtain a balanced dataset, we generate all possible positive pairs ($1\,950\,000$) and then an equal number of negative pairs by randomly sampling functions from different projects. Using an 80/20 split, we obtain $3\,120\,000$ training pairs and $780\,000$ validation pairs. For testing, we adopt the same setup as~\cite{DBLP:conf/ccs/LiQY21} to ensure comparability. Specifically, we compile \textit{GNU libc}~\cite{libc}, \textit{OpenSSH}~\cite{openssh}, and \textit{OpenSSL}~\cite{openssl} in a Docker container (Ubuntu 18.04, GCC-9), producing $52$ binaries. From these, we construct a balanced test set using the same methodology described above. None of the projects used for training and validation (binutils, diffutils, findutils) appears in the evaluation corpus of Section~\ref{sec:evaluation}. The test projects (GNU libc, OpenSSH, and OpenSSL) do reappear in that corpus, but are used exclusively to test the \ac{GNN}, never to train it. By construction, therefore, nothing seen during representation learning or threshold calibration is reused, at the artifact level, in the downstream evaluation.

\par\vskip 2pt\noindent\textbf{Experimental Settings.} 
For this experiment, we test our \acl{gnn} with the same configuration as in the latter experiments described in Section~\ref{sec:evaluation}. We keep the embedding size of PalmTree~\cite{DBLP:conf/ccs/LiQY21} as $128$; on top of that, there is our \acs{GNN} with output dimension as $128$, and an internal dimension of $512$. The reason for such large dimensions lies in the complexity of the functions' structures we want to capture: a network too small would not be able to generalize enough, whereas a network too big would affect the usability, causing the distance of any two data points not of interest anymore (making all vectors distant from each other due to a too high-dimensional space). Following the extrinsic evaluation proposed by Li et al.~\cite{DBLP:conf/ccs/LiQY21} (the most similar test to our purpose), we test our \acs{GNN} with labeled pairs of functions, assessing whether the model can correctly classify functions. In particular, as labels, we assign the expected value of the cosine similarity between the functions within the same pair: we assign the label `1` to positive pairs (the resulting embeddings are parallel vectors), and assign the label `0` to negative pairs (the resulting embeddings are orthogonal vectors). The minimum value `-1` was not considered, as the resulting embeddings would be anti-parallel, which, from a geometric point of view, would result in compressing all the embeddings into a single direction. Lastly, for training, we select $175$ epochs with a learning rate of $0.0001$.

\par\vskip 2pt\noindent\textbf{Experimental Results.} To enable a fair comparison with the results reported by Li et al.~\cite{DBLP:conf/ccs/LiQY21}, we evaluate our model on the same test set (described in Section~\ref{sec:emb_gen_val}) and under the same experimental conditions. Our model outperforms the original PalmTree evaluation ($0.997$ vs. $0.921$, respectively; see Appendix~\ref{apx:detailed_results}). This advantage comes from the training task of the \acs{GNN}. We use a dataset with higher variance, covering different compilers and compilation flags. This training set enables our \acs{GNN} to generalize more effectively to new, unseen data. Moreover, we analyze the behavior of the learned embedding space by evaluating pairs of similar and dissimilar functions. Similar function pairs consistently obtain high cosine similarity scores (above $0.9$), while dissimilar pairs exhibit lower similarity values (around $0.5$). This indicates that the generated embeddings preserve meaningful semantic relationships and provide a suitable representation for function similarity analysis. We also attempted to compare against Asm2Vec~\cite{DBLP:conf/sp/DingFC19}; however, no official implementation is available. Using an unofficial reimplementation~\cite{asm2vec_pytorch} on our dataset, we obtained results too poor to provide a meaningful comparison; thus, we exclude them.

%% file: sections/experiments.tex
\section{LibSeeker~Evaluation}
\label{sec:evaluation}
The goal of our evaluation is to assess whether LibSeeker~provides a reliable and practical solution for library identification in statically linked binaries. Specifically, we evaluate its effectiveness compared to existing approaches, its ability to identify embedded libraries across different compilation scenarios, and its scalability to large-scale binary analysis. We answer the following research questions:

\noindent
\textbf{RQ1.} \textit{How well does LibSeeker~perform compared with the current state of the art?}

\noindent
\textbf{RQ2.} \textit{How well does LibSeeker~identify libraries imported into statically linked executables?}

\noindent
\textbf{RQ3.} \textit{How well does LibSeeker~scale to large collections of statically linked binaries?}

\noindent
\textbf{RQ4.} \textit{Given an identified library, can LibSeeker~correctly determine its version?}

\noindent
\textbf{RQ5.} \textit{Given an identified library, can LibSeeker~recognize it across different compiler toolchains?}

The first research question evaluates LibSeeker~against existing approaches. The second measures its effectiveness in identifying libraries embedded in statically linked binaries. The third investigates the scalability of the approach when applied to large binary collections. The fourth evaluates robustness to library evolution by assessing version identification. The fifth studies robustness to compilation variability by analyzing the impact of different compiler toolchains and compiler versions.

\par\vskip 2pt\noindent\textbf{Dataset description.}
To evaluate our tool across a wide and representative range of real-world scenarios, we select $18$ well-known open-source projects and manually verify their dependencies to ensure diversity. Although the binaries are compiled with debug symbols, they are analyzed as if stripped to better reflect real-world deployment. As for the ground truth, we run `ldd` on a dynamically linked build of the same project to obtain its dependency set, which serves as a conservative approximation of the dependencies in the statically linked binary. This approximation may include libraries reported by `ldd` that are not actually incorporated during static linking (e.g., due to dead \acs{CU} elimination), thereby biasing the evaluation toward underestimating LibSeeker's recall rather than overestimating its precision. Moreover, rather than limiting our scope to the standard C library and a handful of commonly used ones, we deliberately target a broader landscape of $126$ open-source libraries across $58$ projects. On the binary side, we compile all projects statically using both GCC-13 and Clang-18 (if supported) across four optimization levels: \verb|O0|, as an un-optimized baseline; \verb|O2|, representative of the most common real-world compilation settings; \verb|O3|, which triggers aggressive optimizations; and \verb|Os|, which prioritizes code size reduction. Together, these flags apply a range of compiler transformations, including inlining, dead-code elimination, binary debloating, and other structural modifications that can significantly alter the layout and content of the resulting binary. Across all configurations, this yielded a total of $1\,336$ binaries. To address RQ4, we consider three versions of each library: a default baseline, a close variant (e.g., a minor previous release), and a significantly older one (e.g., a major previous release), thereby broadening the range of conditions under which our tool is evaluated. Lastly, to consider cross-compiler library recognition (RQ5), we also compile all libraries with both GCC-13 and GCC-9 at the default optimization level. This corpus of libraries and binaries is entirely disjoint from the training and validation datasets used in Section~\ref{sec:emb_gen_val}, ensuring that no binary, library, or compilation unit seen during \acs{GNN} training is reused for evaluation.

\par\vskip 2pt\noindent\textbf{Experimental Metrics.}
We consider three performance metrics: Precision (P), Recall (R), and F1-score (see Appendix~\ref{apx:formulas} for the formulas). We exclude accuracy (A), except during hyperparameter selection, because library identification is a highly imbalanced task: each binary depends on only a few libraries, resulting in a large majority of \acsp{TN} (two orders of magnitude higher). Consequently, accuracy is dominated by negative samples and is less informative than precision, recall, and F1-score.

\begin{figure}[tb]
    \centering
    \hspace{-0.7cm}
    \includegraphics[width=.8\columnwidth,trim=0 3mm 0 3mm,clip]{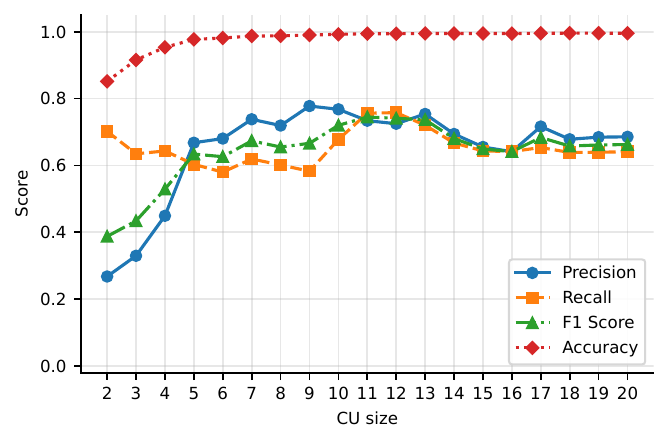}
     \Description{Performance metrics as a function of the minimum CU size. CU size 1 corresponds to function-level identification and is excluded, as this work focuses on CU-level matching.}
    \caption{Performance metrics across \acs{CU} sizes. Size 1 (function-level matching) is excluded as out of scope.}
    \label{fig:metrics}
\end{figure}

\par\vskip 2pt\noindent\textbf{Hyperparameters Selection.}
Before running our tests for library identification, we select the hyperparameters of our pipeline: \verb|sim_thresh|, \verb|min_size_cu|, and \verb|min_cu_lib|. The first one,\\\verb|sim_thresh|, is a direct consequence of the results discussed in Section~\ref{sec:emb_gen_val}. The evaluation of our Gemini-based \ac{GNN} shows that the cosine-similarity threshold used to determine whether two functions are identical can be set to $0.99$ without degrading performance. Instead, we optimize the remaining two hyperparameters through an empirical search performed on a disjoint dataset, assessing their impact across different values of \verb|min_size_cu| and \verb|min_cu_lib|. In short, these last two thresholds enable us to properly combine our model results with the proposed heuristics, thereby minimizing \acsp{FP} and exploring the boundaries within which LibSeeker~can perform optimally. Moreover, this selection process aims at confirming the validity of the designed matching algorithm and the granularity at which it is applied by assessing how well LibSeeker~can determine whether a \acl{cu} has been included. This step assumes that our trained model can supply an initial candidate for matching a \acs{CU}---an anchor. If one is provided, we proceed to the next step; otherwise, in the absence of such an anchor, the \acl{cu} under analysis is considered unmatched, as the starting point for our search is unknown, resulting in an overly broad search scope. The anchor is identified as the pair of functions with the highest similarity score, provided that score exceeds $0.9$. In this scenario, it is essential to note that the anchor itself may not always be accurate, as it may be misrecognized by our model. Therefore, we evaluate how LibSeeker~performs even under unreliable or noisy conditions, i.e., when faulty premises are provided to the matching algorithm.  Specifically, we consider precision (P), recall (R), accuracy (A), and F1-score, with results detailed in Figure~\ref{fig:metrics}. We consider a \acf{TP} case when a library's \acl{cu} is present (the reference baseline is identified via the binary's symbols) and it is matched with a \verb|sim_thresh| value higher than $0.99$. Likewise, a \acf{TN} case verifies when a library's \acs{CU} that has not been imported does not match any subset of functions within the binary with a high-enough similarity threshold. As illustrated in Figure ~\ref{fig:metrics}, all metrics show a clear trend of improvement as the minimum \acs{CU} size threshold is increased. This presents a trade-off: while a higher threshold improves the metrics' results, it also reduces the number of \acsp{CU} included in the analysis (i.e., the support). We select \verb|min_size_cu| to $10$ as a compromise that balances reliable performance with broad data coverage, preventing the exclusion of too many smaller \acsp{CU}. The high precision of our matching algorithm suggests that \verb|min_cu_lib| can be set as low as $1$, although a more complex interplay between these two thresholds could be a subject for future exploration. A final observation regarding the Accuracy metric should be made. As \verb|min_size_cu| increases, accuracy trends toward $1$. However, this should not be mistaken for a proportional improvement in the heuristic's performance. Instead, it is an artifact of the changing relative weights of \acsp{TN} and \acsp{TP}. As support shrinks, these samples decrease disproportionately, leading the \acs{TN} portion to dominate the calculation. Thus, while the F1-score provides a more robust measure of performance, the accuracy score becomes increasingly inflated and misleading.

The final hyperparameter configuration follows: (i) \verb|sim_thresh| is set to $0.99$, requiring a matched \acs{CU} to achieve an average similarity score of at least $0.99$; (ii) \verb|min_size_cu| is set to $10$, filtering out smaller \acsp{CU}, which are considered unreliable due to their limited discriminative information; (iii) \verb|min_cu_lib| is set to $1$, requiring at least one sufficiently large matched \acs{CU} for a library to be considered imported. With such a setup, a library is considered to be matched if there is at least one \acl{cu} (to be compliant with \verb|min_cu_lib| threshold) that is large enough to be considered (according to \verb|min_size_cu|, it has to contain at least 10 functions) with an average similarity score higher than \verb|sim_thresh|. This means that partial matches of functions belonging to the same \acl{cu} may not be sufficient to mark that \acs{CU} as a match. The same reasoning applies to the library itself: matching some sparse functions, even with a very high similarity score, may not be sufficient to consider the entire library matched. In other words, the markers for a library to be matched are \acsp{CU} as a whole rather than single functions, but such \acsp{CU} must be big enough in terms of size. Accordingly, we will have \acs{TP} samples when both our tool and the ground truth mark a library as a dependency.

\subsection{Existing Works Comparison (RQ1)}

\begin{table}[tb]
    \centering
    \caption{Library identification performance on libc, non-standard, and aggregated datasets. M/A: missing artifact; Uns.: unsupported. BinShape F1 is taken from the paper.}
    \label{tab:soa_comparison}

        \footnotesize
        \setlength{\tabcolsep}{3.5pt}
        \renewcommand{\arraystretch}{0.9}
        \begin{tabular}{@{}l*{10}{c}@{}}
            \toprule
            & \multicolumn{3}{c}{\textbf{LibC}}
            & \multicolumn{4}{c}{\textbf{Other Libraries}}
            & \multicolumn{3}{c}{\textbf{Aggregate}} \\
            \cmidrule(lr){2-4}
            \cmidrule(lr){5-8}
            \cmidrule(l){9-11}
            \textbf{Method}
            & P & R & F1
            & P & R & F1 & FPR
            & P & R & F1 \\
            \midrule
            IDA FLIRT
                & 1.00 & 1.00 & 1.00
                & 0.08 & 0.60 & 0.15 & 0.03
                & 0.25 & 0.84 & 0.38 \\
            BSim
                & 1.00 & 1.00 & 1.00
                & 0.01 & 1.00 & 0.02 & 0.72
                & 0.02 & 1.00 & 0.04 \\
            BinShape
                & M/A & M/A & 0.89
                & M/A & M/A & M/A & M/A
                & M/A & M/A & M/A \\
            MANTILLA
                & 1.00 & 0.96 & 0.98
                & Uns. & Uns. & Uns. & Uns.
                & Uns. & Uns. & Uns. \\
            BinCoFer
                & 0.02 & 1.00 & 0.05
                & 0.01 & 0.50 & 0.02 & 0.98
                & 0.06 & 0.85 & 0.11 \\
            \midrule
            \textbf{LibSeeker}
                & \textbf{1.00} & \textbf{1.00} & \textbf{1.00}
                & \textbf{0.45} & \textbf{0.29} & \textbf{0.35} & \textbf{0.001}
                & \textbf{0.85} & \textbf{0.74} & \textbf{0.79} \\
            \bottomrule
        \end{tabular}

\end{table}

Comparing with the state of the art is essential for project validation. However, only a small number of related works provide access to source code or datasets, preventing fair comparisons. Even with in-house re-implementations, important details would be missing, compromising reproducibility. Despite these limitations, we tried to evaluate LibSeeker~against prior work, within the limits of the availability of artifacts and/or datasets. Furthermore, we distinguish C standard library recognition~\cite{CLangugageLibrary} from other library identification tasks, since prior work has mainly focused on the former. The left side of Table~\ref{tab:soa_comparison} reports libc detection results, where all approaches achieve high performance due to its mandatory inclusion in statically linked binaries for program initialization.

LibDB~\cite{DBLP:conf/msr/TangWZHLZ22} is not included in the table because the released source code is not functional. Similarly, BinShape~\cite{DBLP:conf/dimva/Shirani0D17} cannot be evaluated, as its authors did not release either the source code or an artifact. Nevertheless, we report the F1-score of $0.89$ for Standard C library recognition based on the results presented in the original BinShape paper. This performance is relatively low compared with the near-perfect results achieved by the other approaches. MANTILLA, despite being specifically designed for libc recognition, also exhibits minor errors. The central column of Table~\ref{tab:soa_comparison} reports results for libraries other than libc. This setting is inherently more challenging and provides a stronger assessment of generalization capabilities, as it considers less common libraries. However, the evaluation is constrained by artifact limitations: BinShape cannot be reproduced, and MANTILLA is limited by design to libc variants (e.g., musl and uclibc), with no clear support for extending the analysis to additional libraries. Among the evaluated tools, IDA FLIRT~\cite{hexrays_flirt} provides the broadest applicability, although it achieves limited performance in this scenario, as also acknowledged in its documentation. BinCoFer~\cite{DBLP:journals/jss/ZouZZWSF25} is another approach with a publicly available artifact for library identification. However, the artifact is incomplete and required execution and compatibility fixes, including resolving hardcoded paths and broken dependencies, to enable execution on our dataset.\footnote{The fine-tuned jTrans model used by BinCoFer was not publicly available. Although we contacted the authors to request access, we did not receive a response.} We use the public jTrans checkpoint without retraining, retaining the repository's hyperparameters: MI selection fraction ($0.2$), cosine similarity threshold for weighting ($0.8$), and final detection threshold ($0.8$). No tuning was performed, and modifications were limited to embedding-format compatibility and execution fixes, preserving the detection methodology. Thus, our results reflect the publicly reproducible configuration rather than the unavailable fine-tuned model. Despite the strong results reported in the original paper, our evaluation highlights several limitations. In particular, BinCoFer achieves considerably lower performance on libc recognition than expected, and the same trend holds when excluding libc and considering only other libraries. Moreover, its results indicate a strong preference for recall over precision, leading to a higher false positive rate (FPR), as shown in Table~\ref{tab:soa_comparison}. We also evaluated Ghidra's BSim~\cite{ghidra, ghidra_bsim} using documented default settings without tuning, ensuring reproducibility and avoiding test-set-driven optimization. BSim achieves F1-scores of $1.00$ on libc, $0.02$ on other libraries, and $0.04$ overall, illustrating the limitations of function-level similarity for general-purpose library identification. Both BSim and IDA FLIRT were evaluated using public configurations, whereas BinCoFer's evaluation remains constrained by its incomplete artifact. Results for BinShape, MANTILLA, and BinCoFer should therefore be interpreted as indicative comparisons, as they are affected by differences in dataset availability, supported functionality, or missing artifacts. In contrast, LibSeeker~maintains perfect performance on libc detection and achieves a more balanced trade-off for other libraries. Although its F1 decreases in this more challenging scenario, it still offers a clear improvement over existing approaches and highlights opportunities for future refinement and extension. To support reproducibility, we release our framework’s source code, prototype, and datasets.

\subsection{Library Identification (RQ2)}
\label{sec:exp2}

\begin{table}[tb]
    \centering
    \caption{Precision (P), recall (R), and F1-score across optimization levels by research question (RQ).}
    \label{tab:exp_results}
    \setlength{\tabcolsep}{4pt}
    \small
    \begin{tabular}{@{}l*{9}{c}@{}}
        \toprule
        & \multicolumn{3}{c}{\textbf{RQ2}}
        & \multicolumn{3}{c}{\textbf{RQ4}}
        & \multicolumn{3}{c}{\textbf{RQ5}} \\
        \cmidrule(lr){2-4}
        \cmidrule(lr){5-7}
        \cmidrule(l){8-10}
        \textbf{Config.}
        & \textbf{P} & \textbf{R} & \textbf{F1}
        & \textbf{P} & \textbf{R} & \textbf{F1}
        & \textbf{P} & \textbf{R} & \textbf{F1} \\
        \midrule
        O0 & 0.86 & 0.70 & 0.78
           & 0.29 & 0.70 & 0.41
           & 0.97 & 0.70 & 0.82 \\
        O2 & 0.82 & 0.78 & 0.80
           & 0.29 & 0.77 & 0.42
           & 0.93 & 0.78 & 0.85 \\
        O3 & 0.83 & 0.78 & 0.80
           & 0.29 & 0.76 & 0.41
           & 0.94 & 0.78 & 0.85 \\
        Os & 0.86 & 0.70 & 0.77
           & 0.29 & 0.69 & 0.41
           & 0.97 & 0.70 & 0.81 \\
        \midrule
        \textbf{Overall}
           & 0.85 & 0.74 & 0.79
           & 0.29 & 0.73 & 0.41
           & 0.95 & 0.74 & 0.83 \\
        \bottomrule
    \end{tabular}
\end{table}

\begin{figure*}[t]
    \centering
    \includegraphics[width=.41\textwidth,trim=0 3mm 0 3mm,clip]{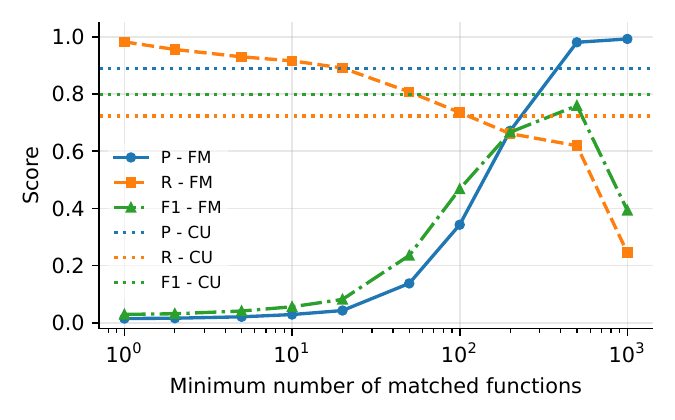}
    \hspace{0.1\textwidth}\includegraphics[width=.41\textwidth,trim=0 3mm 0 3mm,clip]{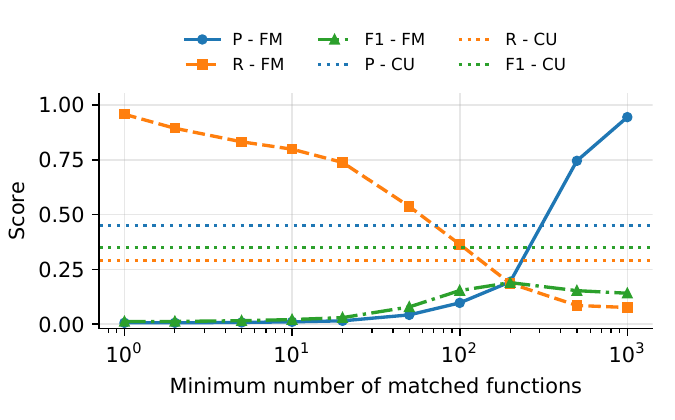}
    \caption{FM vs.\ CU matching for aggregate dataset (left) and non-libc dataset (right).}
    \Description{Precision, recall, and F1-score across minimum match counts and CU sizes.}
    \label{fig:fm_cu}
\end{figure*}

For the experiment, we use only the baseline version of each library (one version per library, compiled in advance with GCC-13 at the default optimization level). From them, we extract the \aclp{cu} and then analyze each binary to identify imported \acsp{CU}. We compare the results obtained with the generated ground truth to construct a matrix for each analyzed binary. We proceed by calculating the Precision, Recall, and F1-score, as reported in Table~\ref{tab:exp_results} (see Appendix~\ref{apx:detailed_results} for more details). As shown in the overall results, the Precision metric is high, indicating that our tool effectively identifies positive matches and rarely misclassifies a library as a dependency. At the same time, it may miss some true dependencies (\acs{FN} samples), as identified by the Recall metric. These results are a direct consequence of setting the \verb|sim_thresh| threshold to a high value, resulting in a more conservative model that prioritizes precision over recall. However, a good overall balance is maintained, as evidenced by an F1-score of $0.79$. More generally, all the thresholds we set beforehand affect these results. For instance, the \verb|min_size_cu| threshold defines the set of \aclp{cu} used for matching based on their size. Thus, libraries made by \aclp{cu} with a size smaller than the threshold might be detected, but, since untrusted, will never be marked as imported. On the contrary, if we had considered all the \aclp{cu} as valid, despite their size, our results would have been adversely affected, generating a high number of \acsp{FP} (although with a reduced number of \acsp{FN}). Therefore, the entire trade-off lies in finding the correct hyperparameters to tune the tool for the final scope, depending on how many \acsp{FP} and \acsp{FN} are tolerated. Therefore, depending on the use case, thresholds can be adjusted to prioritize one metric over the others. Comparing the results of this experiment with those presented in Figure~\ref{fig:metrics}, we observe a slight improvement. This discrepancy is expected: library-level matching aggregates individual \acs{CU} results, which can hide errors at the \acs{CU} level, particularly for \acsp{FN}. To clarify, let us assume there is an imported library of size $10$ \aclp{cu}, large enough to be matched. Correctly matching only one \acs{CU} would yield a single \acs{TP} and nine \acsp{FN}, leading to poor performance. In contrast, when performing library-level matching, as done in this experiment, identifying just one \acs{CU} as a match is enough to classify the library as imported. This results in one \acs{TP} and no additional errors. Consequently, a single \acs{TP} at the library level can obscure many of the \acsp{FN} at the \acs{CU} level. In conclusion, ignoring the smaller-than-threshold \aclp{cu} and setting a high similarity threshold help our tool produce more reliable results, accepting a trade-off between \acsp{FP} and \acsp{FN}. In the end, some smaller libraries might not be correctly identified, but the overall results are quite balanced. Moreover, we attempt to gain a deeper understanding of how our tool behaves under different optimization levels, as shown in Table~\ref{tab:exp_results}. There are no significant differences in the metrics we analyze across different optimization flags. Such a result is twofold: on one side, it proves the capabilities of our tool in generalizing to unseen data, despite the level of optimization (even considering the most aggressive ones, O3 and Os); on the other, it also reflects that \aclp{cu} are imported as they are, without any further optimization, despite the level of optimization adopted when compiling the binary from source. This is the reason why the experiments are not affected by such a variable. Detailed per-binary results are in Appendix~\ref{apx:detailed_results}. We further investigated the $458$ apparent false negatives on non-libc libraries, accounting for ground-truth inaccuracies: dependencies inferred from dynamic builds may be absent from static executables. To verify library presence, we compared retained ELF symbols against uniquely identifiable functions in the corresponding static archives, using symbols only for validation, not identification. Consistent with Section~\ref{sec:evaluation}, \acs{CU} eligibility requires at least $10$ defined function symbols in the original library object, independently of executable-level recovery. Under our object-level linking assumptions, imported \acsp{CU} retain their constituent functions, and subthreshold \acsp{CU} count as unmatched rather than being excluded. Of the $458$ cases, library presence was confirmed in $265$: $209$ involved eligible \acsp{CU} that LibSeeker failed to match, while $56$ showed evidence only of subthreshold \acsp{CU}. The remaining $193$ could not be confirmed. Thus, the \acs{CU}-size threshold explains only a minority of confirmed misses, while most involve eligible \acsp{CU}. Although approximate ground truth may underestimate recall, the $209$ confirmed matching failures remain unaffected. Consequently, lowering the \acs{CU}-size threshold alone cannot be assumed to improve the precision-recall trade-off. We further evaluate the advantage of matching at the \acs{CU} level rather than relying solely on function-level similarity for library identification. In this experiment, two functions are considered a match if their similarity score exceeds $0.95$, and a library is identified when at least a given number of functions satisfy this criterion (e.g., FM-100 requires at least $100$ matched functions). As shown in Figure~\ref{fig:fm_cu}, \acs{CU} matching consistently outperforms function-level matching across all evaluated configurations. The difference is particularly evident for low thresholds, where function-level matching achieves high recall but extremely poor precision, as a small number of similar functions is insufficient evidence that a library is present. Increasing the number of required function matches improves precision, reaching the highest F1-score ($0.76$) at a threshold of $500$ functions. However, recall sharply decreases beyond this point, since such thresholds assume that a large portion of the library is imported. This assumption does not reflect static linking behavior, where only the required \acsp{CU} are incorporated into the binary; therefore, function counts provide a poor approximation of library presence. Conversely, \acs{CU}-level matching directly exploits the granularity imposed by compilation and linking: a matched \acs{CU} provides evidence of a coherent code fragment originating from the same compilation unit, without requiring extensive portions of the library to be present. This enables LibSeeker~to achieve a better precision-recall trade-off than function-level matching. While large libraries can provide enough functions for function-level approaches to become competitive, importing hundreds of functions from a single library is uncommon; in our dataset, only $55$ out of $126$ libraries contain more than $200$ functions. \acs{CU}s therefore offer an appropriate granularity for identifying static libraries. To assess \acs{CU}-aware matching beyond libc, we repeated the comparison on non-libc libraries under identical settings (Figure~\ref{fig:fm_cu}, right). Function-level matching with \verb|min_f_matches|=$200$ achieves precision, recall, and F1-score of $0.19$, $0.18$, and $0.19$, respectively, compared with $0.45$, $0.29$, and $0.35$ for \acs{CU}-level matching. These represent absolute gains of $0.26$, $0.11$, and $0.16$, confirming the benefits of \acs{CU} aggregation beyond libc while highlighting remaining recall limitations.

\subsection{Runtime Scalability (RQ3)}

\begin{figure}[tb]
    \centering
    \includegraphics[width=.78\columnwidth,trim=0 3mm 0 3mm,clip]{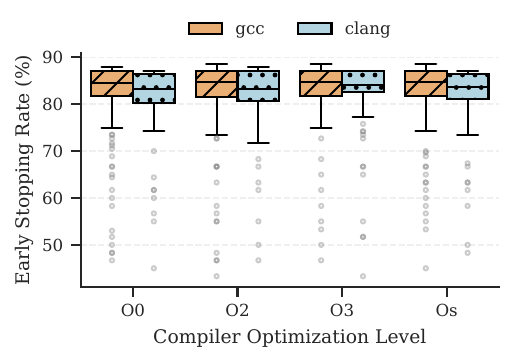}
    \caption{Early-stopping behavior of LibSeeker.}
    \Description{Early-stopping behavior across optimization levels.}
    \label{fig:early_stop}
\end{figure}

\begin{figure}[t]
    \centering
    \includegraphics[width=.78\columnwidth,trim=0 3mm 0 3mm,clip]{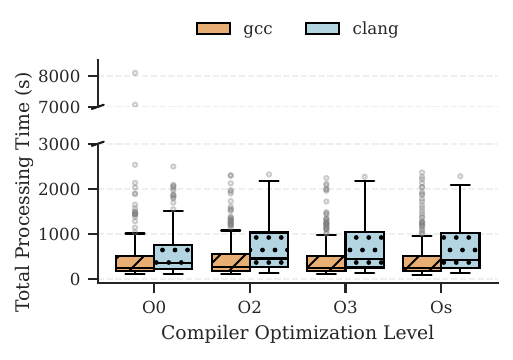}
    \caption{Aggregate analysis time of LibSeeker.}
    \Description{Total analysis time across optimization levels.}
    \label{fig:total_time}
\end{figure}

While the previous experiments evaluate the effectiveness of LibSeeker, this section investigates its computational scalability. The main computational cost originates from the \acs{CU} matching stage, which relies on the Hungarian algorithm with a worst-case complexity of $O(N^3)$ with respect to the number of functions being aligned. Although this complexity can become limiting for large instances, LibSeeker~mitigates unnecessary executions through a similarity-based early-stopping strategy. The matching procedure is performed only when a candidate \acs{CU} contains functions with similarity scores above a predefined threshold; otherwise, the \acs{CU} is immediately discarded as unmatched.

\par\vskip 2pt\noindent\textbf{Micro-Level Efficiency.}
To evaluate the cost of individual binary-library comparisons, we analyze $170\,364$ matching attempts performed during the experimental campaign. As shown in Figure~\ref{fig:early_stop}, the early-stopping mechanism avoids full matching in $83.4\%$ of cases, terminating immediately and avoiding the expensive alignment step. For the remaining cases requiring complete \acs{CU} alignment, the median matching time per binary-library comparison ranges from $1.50$ to $6.00$ seconds across different compilers and optimization levels. These results demonstrate that individual \acs{CU}-level comparisons introduce limited computational overhead and remain practical for large-scale analysis.

\par\vskip 2pt\noindent\textbf{Macro-Level Scalability.}
Although individual comparisons are efficient, these results reveal that scalability is primarily constrained by the exhaustive exploration of the candidate library space rather than by \acs{CU} alignment itself. In our evaluation, each binary is compared against the full library dataset, resulting in an aggregate execution time of approximately $200$ CPU hours. Figure~\ref{fig:total_time} shows that most binaries complete within one hour, while longer executions are associated with larger binaries and less favorable compilation settings. For example, \texttt{sha256sum} compiled with O0 requires up to $8\,093$ seconds due to the increased number of functions and candidate comparisons. Only $75$ binaries exceed the timeout limit, all corresponding to large applications (e.g., \texttt{rsync} and \texttt{ssh}). These results indicate that future scalability improvements should focus on reducing the candidate search space through lightweight pre-filtering or indexing techniques before applying \acs{CU}-level matching.

\subsection{Library Version Identification (RQ4)}
\label{sec:exp3}

\begin{table}[tb]
    \centering
    \caption{Metrics for library version matching across settings}
    \label{tab:metrics_rq3}
    \setlength{\tabcolsep}{3pt}
    \small
    \begin{tabular}{lccc}
        \toprule
        \textbf{Support} & \textbf{Precision} & \textbf{Recall} & \textbf{F1} \\
        \midrule
        \textbf{Full Suite}    & 0.29 & 0.73 & 0.41  \\
        \arrayrulecolor{lightgrey}
        \midrule
        \arrayrulecolor{black}
        \textbf{Minor Hop}     & 0.60 & 0.73 & 0.66  \\
        \textbf{Major Hop}     & 0.56 & 0.70 & 0.62  \\
        \bottomrule
    \end{tabular}
\end{table}

We use all available library versions. We extract the \acsp{CU} from each library and compare the binaries against the resulting corpus. In this evaluation, we analyze LibSeeker's ability to identify the exact library version using the previously introduced metrics, treating different versions of the same library as distinct samples. Table~\ref{tab:metrics_rq3} reports the results under three different experimental settings. Specifically, we evaluate LibSeeker~when provided with: (i) all available library versions (Full Suite); (ii) only the version closest to the one actually linked (Minor Hop); and (iii) only the most distant available version (Major Hop).

\par\vskip 2pt\noindent\textbf{Full Suite.}
Not surprisingly, when considering the full suite of library versions, the results we obtain exhibit a significant drop in precision, while recall remains roughly the same, as shown in the first row of Table~\ref{tab:metrics_rq3} (see Appendix~\ref{apx:detailed_results} for more details). In this scenario, a \acs{TP} occurs if and only if LibSeeker~identifies an imported library with the same version; identifying a library with an incorrect version counts as a \acs{FP}. Consequently, the F1-score drops to $0.41$, primarily due to the lower precision. The performance drop is explained by how changes in the source code affect a compiled library. Some portion of a library might remain stable across different versions, even across major releases; therefore, if those unchanged \acsp{CU} are the ones imported, it would be impossible to distinguish one version from another. Of course, the higher the distance in terms of versions from the used library, the higher the probability that changes in the source code affect all the \aclp{cu}, making it easier to distinguish between the two versions. To summarize, sometimes identifying the correct version is impossible by design; yet it can still be helpful to have hints about which library is a dependency and, eventually, which set of versions might have been used.
Lastly, we evaluate how different optimization flags influence our performance. As shown in Table~\ref{tab:exp_results}, our results remain unchanged compared to the ones of the previous experiment, reinforcing the idea that \acsp{CU} are imported as-is.

\par\vskip 2pt\noindent\textbf{Minor Hop and Major Hop.}
To gain deeper insight into this experiment, we also examine the case where only a subset of versions is available for each library. When only one library version is provided, a \acs{TP} is counted if LibSeeker~correctly identifies the library, regardless of the actual version. Not surprisingly, slicing our library dataset results in a performance boost, as shown in rows 2 and 3 of Table~\ref{tab:metrics_rq3}, particularly in terms of precision, which increases significantly due to the decrease in \acsp{FP}---from $3\,227$ to $859$. Moreover, considering only a minor version downgrade yields slightly better performance, although LibSeeker~still struggles to efficiently distinguish between different versions of the same library. The origin of this problem lies in how changes affect \acsp{CU} themselves, as already discussed. Especially from a reverse engineering perspective, it can strongly help identify the origin of each function. LibSeeker~proves to be reliable enough, even across different versions, offering useful suggestions for classifying each function.

\subsection{Cross-Compiler Library Identification (RQ5)}
\label{sec:exp4}

We consider a scenario where the compilation details of a library are unknown. Specifically, we compile each library from source using two compiler versions, GCC-9 and GCC-13. We then build the evaluation binaries using only GCC-9-compiled libraries and test whether LibSeeker~can identify the corresponding GCC-13-compiled versions. This experiment evaluates whether our matching strategy generalizes across different compilation toolchains, which may introduce substantial variations in generated code, \acs{CU} composition, and function organization. As shown in Table~\ref{tab:exp_results}, LibSeeker~achieves an overall precision of $0.95$, recall of $0.74$, and F1 of $0.83$ (ranging from $0.81$ to $0.85$ across optimizations). The limited variation suggests stable cross-compiler identification across optimization settings, with precision consistently exceeding recall. The slight improvement over Section~\ref{sec:exp2} mainly reflects the narrower evaluation setting: only libraries that are compilable with both compiler versions are considered, resulting in a smaller and potentially easier subset. Although this reduced dataset introduces additional variance, the resulting metrics remain consistent with those of the previous experiment, demonstrating that LibSeeker~maintains stable performance across different compilation scenarios. See Appendix~\ref{apx:detailed_results} for a detailed breakdown.

%% file: sections/conclusion.tex
\section{Conclusion}
\label{sec:conclusion}
In this paper, we addressed the problem of identifying imported libraries in statically linked binaries. We introduced LibSeeker, a novel approach that performs identification at the \acs{CU} level, exploiting the structural organization imposed by compilers and linkers. By combining function embeddings derived from instruction semantics and control-flow structure with \acs{CU}-level matching, LibSeeker~provides a robust abstraction beyond traditional function-level approaches. We evaluated our approach across diverse compilation scenarios, including different optimization settings, library versions, and compilers. The results demonstrate that \acs{CU}-level identification enables accurate and resilient library recognition, validating \aclp{cu} as an effective granularity for binary library analysis.

\par\vskip 2pt\noindent\textbf{Limitations and Future Work.} While the results in Section~\ref{sec:evaluation} validate our approach, LibSeeker~still has limitations. Identification reliability depends on \acs{CU} size: small \acsp{CU} may increase false positives due to short or indistinguishable functions, although a universal lower bound remains challenging to define.  However, our non-libc false-negative analysis shows that most confirmed misses involve eligible \acsp{CU}, highlighting the need to improve matching rather than relax size thresholds to increase coverage without sacrificing precision. Moreover, the current matching algorithm relies on two assumptions: (i) functions imported from a \acs{CU} remain contiguous and preserve their original order, and (ii) function inlining does not disrupt \acs{CU} boundaries. These assumptions may not hold under \acf{LTO}. Future work will investigate more flexible matching strategies to handle inlining, support smaller \acsp{CU}, and improve scalability and library version identification.

%% file: sections/appendices.tex
\section{Open Science}
In accordance with the conference Open Science Expectations, we aim to maximize transparency, reproducibility, and community value. LibSeeker~is publicly available under an open-source license. The source code is available at \url{https://github.com/necst/LibSeeker.git}. We also release two datasets: one for training and testing our model, and the other for experimental evaluation. Together with the already pre-compiled binaries and libraries, we also release their source code and repositories to enable future recompilation with different compilers and settings. The datasets are available here: \href{https://osf.io/4x5eh/overview?view_only=b305fe88010142a8ac8634195b540975}{Model Repository Datasets}
, \href{https://mega.nz/folder/e5JDnT7C#NZAw0siKTL7Ko6psjpt-4Q}{Experiment Repository Dataset}. Lastly, we also release a pre-trained model, which is used in this paper for testing and experiments, and can be found at the following URL: \href{https://osf.io/4x5eh/overview?view_only=b305fe88010142a8ac8634195b540975}{Model Repository Datasets}.

\section{ML Theory}
\label{apx:ml_theory}
\par\vskip 2pt\noindent\textbf{Word embeddings.} Embeddings are dense, distributed, fixed-length word vectors built using word co-occurrence statistics following the distributional hypothesis, providing a means of representing words as numerical vectors that capture semantic and syntactic relationships within sentences. Several neural network models are trained for this task, specifically adapted to natural language processing; the most famous ones are BERT~\cite{DBLP:conf/naacl/DevlinCLT19} and Word2Vec~\cite{DBLP:conf/nips/MikolovSCCD13}.

\par\vskip 2pt\noindent\textbf{Graph Neural Networks.} 
\acf{GNN} are a type of neural network capable of working directly on graph-represented data. Graphs are complex, compact data structures that convey a significant amount of information. In fact, the number of layers of information rapidly increases due to connections: each node is carrying its own information, along with some information derived from its incoming and outgoing edges, namely from its neighbors; thus, in the end, the layout of a graph cannot be ignored. The goal of a \acs{GNN} is to combine both these characteristics: the semantic information of each node and the structural information provided by the edges, to build upon them. To function properly, such models require extracting features that semantically characterize graph nodes, and then combining these pieces of information according to the flow of edges to fuse them with the graph's syntactic structure.

\section{Metrics Vademecum}
\label{apx:formulas}
For the sake of completeness, here we report the formulas of the metrics used in this paper. Please note that in the formulas we use abbreviations, specifically: True Positives (TP), False Positives (FP), False Negatives (FN), and True Negatives (TN).

\begin{gather}
    Precision = \frac{TP}{TP+FP} \\
    Recall = \frac{TP}{TP+FN} \\
    F1\_score = \frac{2 \times Precision \times Recall}{Precision+Recall}
\end{gather}

\begin{table}[tb]
    \centering
    \caption{AUC comparison against PalmTree~\cite{DBLP:conf/ccs/LiQY21}.}
    \begin{tabular}{l c c c c}
        \toprule
        \footnotesize
        \textbf{Model} & Asm2Vec & Gemini & PalmTree & \textbf{LibSeeker} \\
        \midrule
        \textbf{AUC}   & 0.823   & 0.866  & 0.921    & \textbf{0.997}       \\
        \bottomrule
    \end{tabular}
    \label{tab:model_comp}
\end{table}

\begin{table}[H]
    \centering
    \caption{Performance details for Experiment 2, broken down by compiler and optimization configuration.}
    \label{tab:compiler_wise_rq1}
    \setlength{\tabcolsep}{5pt}
    \begin{tabular}{lcccccc}
        \toprule
        & \multicolumn{3}{c}{\textbf{GCC}}
        & \multicolumn{3}{c}{\textbf{Clang}} \\
        \cmidrule(lr){2-4}
        \cmidrule(lr){5-7}
        \textbf{Config.}
        & \textbf{P} & \textbf{R} & \textbf{F1}
        & \textbf{P} & \textbf{R} & \textbf{F1} \\
        \midrule
        O0 & 0.87 & 0.74 & 0.80 & 0.85 & 0.62 & 0.72 \\
        O2 & 0.82 & 0.86 & 0.84 & 0.85 & 0.62 & 0.72 \\
        O3 & 0.82 & 0.85 & 0.84 & 0.85 & 0.62 & 0.72 \\
        Os & 0.87 & 0.74 & 0.80 & 0.84 & 0.62 & 0.71 \\
        \midrule
        \textbf{Overall}
            & \textbf{0.84} & \textbf{0.79} & \textbf{0.82}
            & \textbf{0.85} & \textbf{0.62} & \textbf{0.72} \\
        \bottomrule
    \end{tabular}
\end{table}

\section{Algorithm Deep Dive}
\label{apx:alg_details}
\begin{algorithm}[tb]
    \caption{LibSeeker's matching algorithm.}
    \label{alg:match}
    \small
    \begin{algorithmic}[1]
        \STATE \textbf{procedure} \textsc{MatchCU}$(B, CU, N, th, min\_size\_cu)$
        \STATE $Sim\_Mat \gets 0$, $Best\_CU\_sim \gets -\infty$ \COMMENT{Stage 1}
        \FORALL{$(f_i,f_j) \in Functions(B) \times Functions(CU)$}
            \STATE $Sim\_Mat[f_i][f_j] \gets cos\_sim(f_i,f_j)$
        \ENDFOR
        \STATE $Best\_F \gets argmax(Sim\_Mat)$
        \STATE $windows \gets \{s \in slices(N,Functions(B)) \mid Best\_F \in s\}$
        \FOR[Stage 2]{$w \in windows$}
            \STATE $w\_sim \gets Hungarian\_Algorithm(w)$
            \IF{$w\_sim > Best\_CU\_sim$}
                \STATE $Best\_CU \gets w$, $Best\_CU\_sim \gets w\_sim$
            \ENDIF
        \ENDFOR
        \STATE $avg\_sim \gets avg(Best\_CU)$ \COMMENT{Stage 3}
        \IF{$avg\_sim \geq th \wedge N \geq min\_size\_cu$}
            \STATE $Best\_CU\ is\ marked$
        \ENDIF
        \STATE \textbf{end procedure}
    \end{algorithmic}
\end{algorithm}

Algorithm~\ref{alg:match} presents the pseudocode used to determine whether a given CU is present in the binary under analysis. First, it computes pairwise function similarities and identifies candidate windows containing the highest-scoring binary function. Then, it applies the Hungarian algorithm to each window to identify the best match. Finally, the CU is marked as present if the average similarity and CU size satisfy the predefined thresholds.

\section{Detailed Experimental results}
\label{apx:detailed_results}
Here, we report more insights for the experiment we conducted. Table~\ref{tab:model_comp} reports results from the original PalmTree evaluation, to be compared with LibSeeker's results under the same experimental conditions. Moreover, Table~\ref{tab:compiler_wise_rq1} and Table~\ref{tab:perf_metrics_bin_exp1} refer to Experiment 2 (see Section~\ref{sec:exp2}), with a detailed rundown of performance compiler-wise and binary per binary. Table~\ref{tab:perf_metrics_bin_exp2} refers to Experiment 4 (see Section~\ref{sec:exp3}), when the Full Suite of library is used; at last, Table~\ref{tab:perf_metrics_bin_exp3} refers to Experiment 5 (see Section~\ref{sec:exp4}).% 

\aptLtoX{\begin{table*}[tb]
\caption{Experiment 2 detailed results: F1-scores categorized by program, compiler, and optimization level. Dashes ('-') indicate unavailable data for binaries that fail to compile with Clang under static compilation or unfinished jobs when analyzing the binary due to a time limit.}
\label{tab:perf_metrics_bin_exp1}
\centering
\resizebox{\linewidth}{!}{%
\begin{tabular}[t]{lcccccccc}
        \toprule
        & \multicolumn{4}{c}{\textbf{GCC-13}} & \multicolumn{4}{c}{\textbf{Clang-18}} \\
        \cmidrule(lr){2-5}
        \cmidrule(lr){6-9}
        \multirow{-2}{*}{\textbf{Binary}} & \textbf{O0} & \textbf{O2} & \textbf{O3} & \textbf{Os} & \textbf{O0} & \textbf{O2} & \textbf{O3} & \textbf{Os} \\
        \midrule
        {[} & - & - & - & - & - & - & - & - \\
        b2sum & 1.0 & - & 1.0 & 1.0 & - & - & - & - \\
        base32 & 1.0 & 1.0 & 1.0 & 1.0 & - & - & - & - \\
        base64 & 1.0 & 1.0 & 1.0 & 1.0 & - & - & - & - \\
        basename & 1.0 & 1.0 & 1.0 & 1.0 & - & - & - & - \\
        basenc & 1.0 & 1.0 & 1.0 & 1.0 & - & - & - & - \\
\bottomrule
    \end{tabular}
    \begin{tabular}[t]{lcccccccc}
        \toprule
        & \multicolumn{4}{c}{\textbf{GCC-13}} & \multicolumn{4}{c}{\textbf{Clang-18}} \\
        \cmidrule(lr){2-5}
        \cmidrule(lr){6-9}
        \multirow{-2}{*}{\textbf{Binary}} & \textbf{O0} & \textbf{O2} & \textbf{O3} & \textbf{Os} & \textbf{O0} & \textbf{O2} & \textbf{O3} & \textbf{Os} \\
        \midrule
        join & 1.0 & 1.0 & 1.0 & 1.0 & - & - & - & - \\
        kill & 1.0 & 1.0 & 1.0 & 1.0 & 1.0 & 1.0 & 1.0 & 1.0 \\
        last & 1.0 & 1.0 & 1.0 & 1.0 & 1.0 & 1.0 & 1.0 & 1.0 \\
        less & 0.8 & 0.8 & 0.8 & 0.8 & 0.8 & 0.8 & 0.8 & 0.8 \\
        lessecho & 1.0 & 1.0 & 1.0 & 1.0 & 1.0 & 1.0 & 1.0 & 1.0 \\
        lesskey & 1.0 & 1.0 & 1.0 & 1.0 & 1.0 & 1.0 & 1.0 & 1.0 \\
\bottomrule
    \end{tabular}
    \begin{tabular}[t]{lcccccccc}
        \toprule
        & \multicolumn{4}{c}{\textbf{GCC-13}} & \multicolumn{4}{c}{\textbf{Clang-18}} \\
        \cmidrule(lr){2-5}
        \cmidrule(lr){6-9}
        \multirow{-2}{*}{\textbf{Binary}} & \textbf{O0} & \textbf{O2} & \textbf{O3} & \textbf{Os} & \textbf{O0} & \textbf{O2} & \textbf{O3} & \textbf{Os} \\
        \midrule
        sed & 0.4 & 0.4 & 0.4 & 0.4 & 0.4 & 0.4 & 0.4 & 0.4 \\
        seq & 1.0 & 1.0 & 1.0 & 1.0 & - & - & - & - \\
        setarch & 1.0 & 1.0 & 1.0 & 1.0 & 1.0 & 1.0 & 1.0 & 1.0 \\
        setsid & 1.0 & 1.0 & 1.0 & 1.0 & 1.0 & 1.0 & 1.0 & 1.0 \\
        setterm & 0.8 & 0.8 & 0.8 & 0.8 & 0.8 & 0.8 & 0.8 & 0.8 \\
        sfdisk & - & - & - & - & - & - & - & - \\
\bottomrule
    \end{tabular}%
}
\end{table*}}{\begin{table*}[tb]
\caption{Experiment 2 detailed results: F1-scores categorized by program, compiler, and optimization level. Dashes ('-') indicate unavailable data for binaries that fail to compile with Clang under static compilation or unfinished jobs when analyzing the binary due to a time limit.}
\label{tab:perf_metrics_bin_exp1}
\centering
\resizebox{\linewidth}{!}{%
    \begin{tabular}[t]{lcccccccc}
        \toprule
        & \multicolumn{4}{c}{\textbf{GCC-13}} & \multicolumn{4}{c}{\textbf{Clang-18}} \\
        \cmidrule(lr){2-5}
        \cmidrule(lr){6-9}
        \multirow{-2}{*}{\textbf{Binary}} & \textbf{O0} & \textbf{O2} & \textbf{O3} & \textbf{Os} & \textbf{O0} & \textbf{O2} & \textbf{O3} & \textbf{Os} \\
        \midrule
        {[} & - & - & - & - & - & - & - & - \\
        b2sum & 1.0 & - & 1.0 & 1.0 & - & - & - & - \\
        base32 & 1.0 & 1.0 & 1.0 & 1.0 & - & - & - & - \\
        base64 & 1.0 & 1.0 & 1.0 & 1.0 & - & - & - & - \\
        basename & 1.0 & 1.0 & 1.0 & 1.0 & - & - & - & - \\
        basenc & 1.0 & 1.0 & 1.0 & 1.0 & - & - & - & - \\
\bottomrule
    \end{tabular}%
    \quad
    \begin{tabular}[t]{lcccccccc}
        \toprule
        & \multicolumn{4}{c}{\textbf{GCC-13}} & \multicolumn{4}{c}{\textbf{Clang-18}} \\
        \cmidrule(lr){2-5}
        \cmidrule(lr){6-9}
        \multirow{-2}{*}{\textbf{Binary}} & \textbf{O0} & \textbf{O2} & \textbf{O3} & \textbf{Os} & \textbf{O0} & \textbf{O2} & \textbf{O3} & \textbf{Os} \\
        \midrule
        join & 1.0 & 1.0 & 1.0 & 1.0 & - & - & - & - \\
        kill & 1.0 & 1.0 & 1.0 & 1.0 & 1.0 & 1.0 & 1.0 & 1.0 \\
        last & 1.0 & 1.0 & 1.0 & 1.0 & 1.0 & 1.0 & 1.0 & 1.0 \\
        less & 0.8 & 0.8 & 0.8 & 0.8 & 0.8 & 0.8 & 0.8 & 0.8 \\
        lessecho & 1.0 & 1.0 & 1.0 & 1.0 & 1.0 & 1.0 & 1.0 & 1.0 \\
        lesskey & 1.0 & 1.0 & 1.0 & 1.0 & 1.0 & 1.0 & 1.0 & 1.0 \\
\bottomrule
    \end{tabular}%
    \quad
    \begin{tabular}[t]{lcccccccc}
        \toprule
        & \multicolumn{4}{c}{\textbf{GCC-13}} & \multicolumn{4}{c}{\textbf{Clang-18}} \\
        \cmidrule(lr){2-5}
        \cmidrule(lr){6-9}
        \multirow{-2}{*}{\textbf{Binary}} & \textbf{O0} & \textbf{O2} & \textbf{O3} & \textbf{Os} & \textbf{O0} & \textbf{O2} & \textbf{O3} & \textbf{Os} \\
        \midrule
        sed & 0.4 & 0.4 & 0.4 & 0.4 & 0.4 & 0.4 & 0.4 & 0.4 \\
        seq & 1.0 & 1.0 & 1.0 & 1.0 & - & - & - & - \\
        setarch & 1.0 & 1.0 & 1.0 & 1.0 & 1.0 & 1.0 & 1.0 & 1.0 \\
        setsid & 1.0 & 1.0 & 1.0 & 1.0 & 1.0 & 1.0 & 1.0 & 1.0 \\
        setterm & 0.8 & 0.8 & 0.8 & 0.8 & 0.8 & 0.8 & 0.8 & 0.8 \\
        sfdisk & - & - & - & - & - & - & - & - \\
\bottomrule
    \end{tabular}%
}
\end{table*}}

\aptLtoX{\begin{table*}[tb]
\caption{Experiment 4 detailed results: F1-scores categorized by program, compiler, and optimization level. Dashes ('-') indicate unavailable data for binaries that fail to compile with Clang under static compilation or unfinished jobs when analyzing the binary due to a time limit.}
\label{tab:perf_metrics_bin_exp2}
\centering
\resizebox{\linewidth}{!}{%
    \begin{tabular}[t]{lcccccccc}
        \toprule
        & \multicolumn{4}{c}{\textbf{GCC-13}} & \multicolumn{4}{c}{\textbf{Clang-18}} \\
        \cmidrule(lr){2-5}
        \cmidrule(lr){6-9}
        \multirow{-2}{*}{\textbf{Binary}} & \textbf{O0} & \textbf{O2} & \textbf{O3} & \textbf{Os} & \textbf{O0} & \textbf{O2} & \textbf{O3} & \textbf{Os} \\
        \midrule
        {[} & - & - & - & - & - & - & - & - \\
        b2sum & 1.0 & 1.0 & 1.0 & 0.67 & - & - & - & - \\
        base32 & 1.0 & 1.0 & 1.0 & 0.67 & - & - & - & - \\
        base64 & 1.0 & 1.0 & 1.0 & 0.67 & - & - & - & - \\
        basename & 1.0 & 1.0 & 1.0 & 0.67 & - & - & - & - \\
        basenc & 1.0 & 1.0 & 1.0 & 0.67 & - & - & - & - \\
\bottomrule
    \end{tabular}
    \begin{tabular}[t]{lcccccccc}
        \toprule
        & \multicolumn{4}{c}{\textbf{GCC-13}} & \multicolumn{4}{c}{\textbf{Clang-18}} \\
        \cmidrule(lr){2-5}
        \cmidrule(lr){6-9}
        \multirow{-2}{*}{\textbf{Binary}} & \textbf{O0} & \textbf{O2} & \textbf{O3} & \textbf{Os} & \textbf{O0} & \textbf{O2} & \textbf{O3} & \textbf{Os} \\
        \midrule
        join & 1.0 & 1.0 & 1.0 & 0.67 & - & - & - & - \\
        kill & 1.0 & 0.29 & 0.29 & 0.29 & 1.0 & 1.0 & 1.0 & 1.0 \\
        last & 0.67 & 0.25 & 0.67 & 0.67 & 0.67 & 0.67 & 0.67 & 0.67 \\
        less & 0.57 & 0.44 & 0.5 & 0.44 & 0.57 & 0.57 & 0.57 & 0.57 \\
        lessecho & 1.0 & 1.0 & 1.0 & 1.0 & 1.0 & 1.0 & 1.0 & 1.0 \\
        lesskey & 1.0 & 1.0 & 1.0 & 1.0 & 1.0 & 1.0 & 1.0 & 1.0 \\
\bottomrule
    \end{tabular}
    \begin{tabular}[t]{lcccccccc}
        \toprule
        & \multicolumn{4}{c}{\textbf{GCC-13}} & \multicolumn{4}{c}{\textbf{Clang-18}} \\
        \cmidrule(lr){2-5}
        \cmidrule(lr){6-9}
        \multirow{-2}{*}{\textbf{Binary}} & \textbf{O0} & \textbf{O2} & \textbf{O3} & \textbf{Os} & \textbf{O0} & \textbf{O2} & \textbf{O3} & \textbf{Os} \\
        \midrule
        sed & 0.67 & 0.67 & 0.67 & 0.57 & 0.67 & 0.67 & 0.67 & 0.67 \\
        seq & 1.0 & 1.0 & 1.0 & 0.67 & - & - & - & - \\
        setarch & 1.0 & 0.29 & 0.29 & 0.29 & 1.0 & 1.0 & 1.0 & 1.0 \\
        setsid & 1.0 & 1.0 & 1.0 & 1.0 & 1.0 & 1.0 & 1.0 & 1.0 \\
        setterm & 0.57 & 0.33 & 0.57 & 0.57 & 0.57 & 0.57 & 0.57 & 0.57 \\
        sfdisk & - & - & - & - & - & - & - & - \\
\bottomrule
    \end{tabular}%
}
\end{table*}}{\begin{table*}[tb]
\caption{Experiment 4 detailed results: F1-scores categorized by program, compiler, and optimization level. Dashes ('-') indicate unavailable data for binaries that fail to compile with Clang under static compilation or unfinished jobs when analyzing the binary due to a time limit.}
\label{tab:perf_metrics_bin_exp2}
\centering
\resizebox{\linewidth}{!}{%
    \begin{tabular}[t]{lcccccccc}
        \toprule
        & \multicolumn{4}{c}{\textbf{GCC-13}} & \multicolumn{4}{c}{\textbf{Clang-18}} \\
        \cmidrule(lr){2-5}
        \cmidrule(lr){6-9}
        \multirow{-2}{*}{\textbf{Binary}} & \textbf{O0} & \textbf{O2} & \textbf{O3} & \textbf{Os} & \textbf{O0} & \textbf{O2} & \textbf{O3} & \textbf{Os} \\
        \midrule
        {[} & - & - & - & - & - & - & - & - \\
        b2sum & 1.0 & 1.0 & 1.0 & 0.67 & - & - & - & - \\
        base32 & 1.0 & 1.0 & 1.0 & 0.67 & - & - & - & - \\
        base64 & 1.0 & 1.0 & 1.0 & 0.67 & - & - & - & - \\
        basename & 1.0 & 1.0 & 1.0 & 0.67 & - & - & - & - \\
        basenc & 1.0 & 1.0 & 1.0 & 0.67 & - & - & - & - \\
\bottomrule
    \end{tabular}%
    \quad
    \begin{tabular}[t]{lcccccccc}
        \toprule
        & \multicolumn{4}{c}{\textbf{GCC-13}} & \multicolumn{4}{c}{\textbf{Clang-18}} \\
        \cmidrule(lr){2-5}
        \cmidrule(lr){6-9}
        \multirow{-2}{*}{\textbf{Binary}} & \textbf{O0} & \textbf{O2} & \textbf{O3} & \textbf{Os} & \textbf{O0} & \textbf{O2} & \textbf{O3} & \textbf{Os} \\
        \midrule
        join & 1.0 & 1.0 & 1.0 & 0.67 & - & - & - & - \\
        kill & 1.0 & 0.29 & 0.29 & 0.29 & 1.0 & 1.0 & 1.0 & 1.0 \\
        last & 0.67 & 0.25 & 0.67 & 0.67 & 0.67 & 0.67 & 0.67 & 0.67 \\
        less & 0.57 & 0.44 & 0.5 & 0.44 & 0.57 & 0.57 & 0.57 & 0.57 \\
        lessecho & 1.0 & 1.0 & 1.0 & 1.0 & 1.0 & 1.0 & 1.0 & 1.0 \\
        lesskey & 1.0 & 1.0 & 1.0 & 1.0 & 1.0 & 1.0 & 1.0 & 1.0 \\
\bottomrule
    \end{tabular}%
    \quad
    \begin{tabular}[t]{lcccccccc}
        \toprule
        & \multicolumn{4}{c}{\textbf{GCC-13}} & \multicolumn{4}{c}{\textbf{Clang-18}} \\
        \cmidrule(lr){2-5}
        \cmidrule(lr){6-9}
        \multirow{-2}{*}{\textbf{Binary}} & \textbf{O0} & \textbf{O2} & \textbf{O3} & \textbf{Os} & \textbf{O0} & \textbf{O2} & \textbf{O3} & \textbf{Os} \\
        \midrule
        sed & 0.67 & 0.67 & 0.67 & 0.57 & 0.67 & 0.67 & 0.67 & 0.67 \\
        seq & 1.0 & 1.0 & 1.0 & 0.67 & - & - & - & - \\
        setarch & 1.0 & 0.29 & 0.29 & 0.29 & 1.0 & 1.0 & 1.0 & 1.0 \\
        setsid & 1.0 & 1.0 & 1.0 & 1.0 & 1.0 & 1.0 & 1.0 & 1.0 \\
        setterm & 0.57 & 0.33 & 0.57 & 0.57 & 0.57 & 0.57 & 0.57 & 0.57 \\
        sfdisk & - & - & - & - & - & - & - & - \\
\bottomrule
    \end{tabular}%
}
\end{table*}}

\aptLtoX{\begin{table*}[tb]
\caption{Experiment 5 detailed results: F1-scores categorized by program, compiler, and optimization level. Dashes ('-') indicate unavailable data for binaries that fail to compile with GCC under static compilation or unfinished jobs when analyzing the binary due to a time limit.} 
\label{tab:perf_metrics_bin_exp3}
\centering
\resizebox{\linewidth}{!}{%
    \begin{tabular}[t]{lcccccccc}
        \toprule
        & \multicolumn{4}{c}{\textbf{GCC-13}} & \multicolumn{4}{c}{\textbf{GCC-9}} \\ 
        \cmidrule(lr){2-5}
        \cmidrule(lr){6-9}
        \multirow{-2}{*}{\textbf{Binary}} & \textbf{O0} & \textbf{O2} & \textbf{O3} & \textbf{Os} & \textbf{O0} & \textbf{O2} & \textbf{O3} & \textbf{Os} \\
        \midrule
        {[} & 1.0 & 1.0 & 1.0 & 1.0 & - & - & - & - \\
        b2sum & 1.0 & 1.0 & 1.0 & 1.0 & - & - & - & - \\
        base32 & 1.0 & 1.0 & 1.0 & 1.0 & - & - & - & - \\
        base64 & 1.0 & 1.0 & 1.0 & 1.0 & - & - & - & - \\
        basename & 1.0 & 1.0 & 1.0 & 1.0 & - & - & - & - \\
        basenc & 1.0 & 1.0 & 1.0 & 1.0 & - & - & - & - \\
\bottomrule
    \end{tabular}
    \begin{tabular}[t]{lcccccccc}
        \toprule
        & \multicolumn{4}{c}{\textbf{GCC-13}} & \multicolumn{4}{c}{\textbf{GCC-9}} \\ 
        \cmidrule(lr){2-5}
        \cmidrule(lr){6-9}
        \multirow{-2}{*}{\textbf{Binary}} & \textbf{O0} & \textbf{O2} & \textbf{O3} & \textbf{Os} & \textbf{O0} & \textbf{O2} & \textbf{O3} & \textbf{Os} \\
        \midrule
        ipcs & 1.0 & 1.0 & 1.0 & 1.0 & 1.0 & 1.0 & 1.0 & 1.0 \\
        irqtop & 0.8 & 1.0 & 1.0 & 0.8 & 0.8 & 0.8 & 0.8 & 0.8 \\
        isosize & 1.0 & 1.0 & 1.0 & 1.0 & 1.0 & 1.0 & 1.0 & 1.0 \\
        join & 1.0 & 1.0 & 1.0 & 1.0 & - & - & - & - \\
        kill & 1.0 & 1.0 & 1.0 & 1.0 & 1.0 & 1.0 & 1.0 & 1.0 \\
        last & 1.0 & 1.0 & 1.0 & 1.0 & 1.0 & 1.0 & 1.0 & 1.0 \\
\bottomrule
    \end{tabular}
    \begin{tabular}[t]{lcccccccc}
        \toprule
        & \multicolumn{4}{c}{\textbf{GCC-13}} & \multicolumn{4}{c}{\textbf{GCC-9}} \\ 
        \cmidrule(lr){2-5}
        \cmidrule(lr){6-9}
        \multirow{-2}{*}{\textbf{Binary}} & \textbf{O0} & \textbf{O2} & \textbf{O3} & \textbf{Os} & \textbf{O0} & \textbf{O2} & \textbf{O3} & \textbf{Os} \\
        \midrule
        script & 1.0 & 1.0 & 1.0 & 1.0 & 1.0 & 1.0 & 1.0 & 1.0 \\
        scriptlive & 1.0 & 1.0 & 1.0 & 1.0 & 1.0 & 1.0 & 1.0 & 1.0 \\
        scriptreplay & 1.0 & 1.0 & 1.0 & 1.0 & 1.0 & 1.0 & 1.0 & 1.0 \\
        sed & 0.33 & 0.33 & 0.33 & 0.33 & 0.33 & 0.33 & 0.33 & 0.33 \\
        seq & 1.0 & 1.0 & 1.0 & 1.0 & - & - & - & - \\
        setarch & 1.0 & 1.0 & 1.0 & 1.0 & 1.0 & 1.0 & 1.0 & 1.0 \\
\bottomrule
    \end{tabular}%
}
\end{table*}}{\begin{table*}[tb]
\caption{Experiment 5 detailed results: F1-scores categorized by program, compiler, and optimization level. Dashes ('-') indicate unavailable data for binaries that fail to compile with GCC under static compilation or unfinished jobs when analyzing the binary due to a time limit.} 
\label{tab:perf_metrics_bin_exp3}
\centering
\resizebox{\linewidth}{!}{%
    \begin{tabular}[t]{lcccccccc}
        \toprule
        & \multicolumn{4}{c}{\textbf{GCC-13}} & \multicolumn{4}{c}{\textbf{GCC-9}} \\ 
        \cmidrule(lr){2-5}
        \cmidrule(lr){6-9}
        \multirow{-2}{*}{\textbf{Binary}} & \textbf{O0} & \textbf{O2} & \textbf{O3} & \textbf{Os} & \textbf{O0} & \textbf{O2} & \textbf{O3} & \textbf{Os} \\
        \midrule
        {[} & 1.0 & 1.0 & 1.0 & 1.0 & - & - & - & - \\
        b2sum & 1.0 & 1.0 & 1.0 & 1.0 & - & - & - & - \\
        base32 & 1.0 & 1.0 & 1.0 & 1.0 & - & - & - & - \\
        base64 & 1.0 & 1.0 & 1.0 & 1.0 & - & - & - & - \\
        basename & 1.0 & 1.0 & 1.0 & 1.0 & - & - & - & - \\
        basenc & 1.0 & 1.0 & 1.0 & 1.0 & - & - & - & - \\
\bottomrule
    \end{tabular}%
    \quad
    \begin{tabular}[t]{lcccccccc}
        \toprule
        & \multicolumn{4}{c}{\textbf{GCC-13}} & \multicolumn{4}{c}{\textbf{GCC-9}} \\ 
        \cmidrule(lr){2-5}
        \cmidrule(lr){6-9}
        \multirow{-2}{*}{\textbf{Binary}} & \textbf{O0} & \textbf{O2} & \textbf{O3} & \textbf{Os} & \textbf{O0} & \textbf{O2} & \textbf{O3} & \textbf{Os} \\
        \midrule
        ipcs & 1.0 & 1.0 & 1.0 & 1.0 & 1.0 & 1.0 & 1.0 & 1.0 \\
        irqtop & 0.8 & 1.0 & 1.0 & 0.8 & 0.8 & 0.8 & 0.8 & 0.8 \\
        isosize & 1.0 & 1.0 & 1.0 & 1.0 & 1.0 & 1.0 & 1.0 & 1.0 \\
        join & 1.0 & 1.0 & 1.0 & 1.0 & - & - & - & - \\
        kill & 1.0 & 1.0 & 1.0 & 1.0 & 1.0 & 1.0 & 1.0 & 1.0 \\
        last & 1.0 & 1.0 & 1.0 & 1.0 & 1.0 & 1.0 & 1.0 & 1.0 \\
\bottomrule
    \end{tabular}%
    \quad
    \begin{tabular}[t]{lcccccccc}
        \toprule
        & \multicolumn{4}{c}{\textbf{GCC-13}} & \multicolumn{4}{c}{\textbf{GCC-9}} \\ 
        \cmidrule(lr){2-5}
        \cmidrule(lr){6-9}
        \multirow{-2}{*}{\textbf{Binary}} & \textbf{O0} & \textbf{O2} & \textbf{O3} & \textbf{Os} & \textbf{O0} & \textbf{O2} & \textbf{O3} & \textbf{Os} \\
        \midrule
        script & 1.0 & 1.0 & 1.0 & 1.0 & 1.0 & 1.0 & 1.0 & 1.0 \\
        scriptlive & 1.0 & 1.0 & 1.0 & 1.0 & 1.0 & 1.0 & 1.0 & 1.0 \\
        scriptreplay & 1.0 & 1.0 & 1.0 & 1.0 & 1.0 & 1.0 & 1.0 & 1.0 \\
        sed & 0.33 & 0.33 & 0.33 & 0.33 & 0.33 & 0.33 & 0.33 & 0.33 \\
        seq & 1.0 & 1.0 & 1.0 & 1.0 & - & - & - & - \\
        setarch & 1.0 & 1.0 & 1.0 & 1.0 & 1.0 & 1.0 & 1.0 & 1.0 \\
\bottomrule
    \end{tabular}%
}
\end{table*}}

%% file: references.bib
@inproceedings{DBLP:conf/naacl/DevlinCLT19,
  author       = {Jacob Devlin and
                  Ming{-}Wei Chang and
                  Kenton Lee and
                  Kristina Toutanova},
  editor       = {Jill Burstein and
                  Christy Doran and
                  Thamar Solorio},
  title        = {{BERT:} Pre-training of Deep Bidirectional Transformers for Language
                  Understanding},
  booktitle    = {Proceedings of the 2019 Conference of the North American Chapter of
                  the Association for Computational Linguistics: Human Language Technologies,
                  {NAACL-HLT} 2019, Minneapolis, MN, USA, June 2-7, 2019, Volume 1 (Long
                  and Short Papers)},
  pages        = {4171--4186},
  publisher    = {Association for Computational Linguistics},
  year         = {2019},
  url          = {https://doi.org/10.18653/v1/n19-1423},
  doi          = {10.18653/V1/N19-1423},
  bibsource    = {dblp computer science bibliography, https://dblp.org}
}

@inproceedings{DBLP:journals/corr/abs-1301-3781,
  author       = {Tom{\'{a}}s Mikolov and
                  Kai Chen and
                  Greg Corrado and
                  Jeffrey Dean},
  editor       = {Yoshua Bengio and
                  Yann LeCun},
  title        = {Efficient Estimation of Word Representations in Vector Space},
  booktitle    = {1st International Conference on Learning Representations, {ICLR} 2013,
                  Scottsdale, Arizona, USA, May 2-4, 2013, Workshop Track Proceedings},
  year         = {2013},
  url          = {http://arxiv.org/abs/1301.3781},
  bibsource    = {dblp computer science bibliography, https://dblp.org}
}

@inproceedings{DBLP:conf/ccs/LiQY21,
  author       = {Xuezixiang Li and
                  Yu Qu and
                  Heng Yin},
  editor       = {Yongdae Kim and
                  Jong Kim and
                  Giovanni Vigna and
                  Elaine Shi},
  title        = {PalmTree: Learning an Assembly Language Model for Instruction Embedding},
  booktitle    = {{CCS} '21: 2021 {ACM} {SIGSAC} Conference on Computer and Communications
                  Security, Virtual Event, Republic of Korea, November 15 - 19, 2021},
  pages        = {3236--3251},
  publisher    = {{ACM}},
  year         = {2021},
  url          = {https://doi.org/10.1145/3460120.3484587},
  doi          = {10.1145/3460120.3484587},
  bibsource    = {dblp computer science bibliography, https://dblp.org}
}

@inproceedings{DBLP:conf/sp/DingFC19,
  author       = {Steven H. H. Ding and
                  Benjamin C. M. Fung and
                  Philippe Charland},
  title        = {Asm2Vec: Boosting Static Representation Robustness for Binary Clone
                  Search against Code Obfuscation and Compiler Optimization},
  booktitle    = {2019 {IEEE} Symposium on Security and Privacy, {SP} 2019, San Francisco,
                  CA, USA, May 19-23, 2019},
  pages        = {472--489},
  publisher    = {{IEEE}},
  year         = {2019},
  url          = {https://doi.org/10.1109/SP.2019.00003},
  doi          = {10.1109/SP.2019.00003},
  bibsource    = {dblp computer science bibliography, https://dblp.org}
}

@inproceedings{DBLP:conf/icml/LiGDVK19,
  author       = {Yujia Li and
                  Chenjie Gu and
                  Thomas Dullien and
                  Oriol Vinyals and
                  Pushmeet Kohli},
  editor       = {Kamalika Chaudhuri and
                  Ruslan Salakhutdinov},
  title        = {Graph Matching Networks for Learning the Similarity of Graph Structured
                  Objects},
  booktitle    = {Proceedings of the 36th International Conference on Machine Learning,
                  {ICML} 2019, 9-15 June 2019, Long Beach, California, {USA}},
  series       = {Proceedings of Machine Learning Research},
  volume       = {97},
  pages        = {3835--3845},
  publisher    = {{PMLR}},
  year         = {2019},
  url          = {http://proceedings.mlr.press/v97/li19d.html},
  bibsource    = {dblp computer science bibliography, https://dblp.org}
}

@inproceedings{DBLP:conf/icse/YuAWKEF23,
  author       = {Shih{-}Yuan Yu and
                  Yonatan Gizachew Achamyeleh and
                  Chonghan Wang and
                  Anton Kocheturov and
                  Patrick Eisen and
                  Mohammad Abdullah Al Faruque},
  title        = {{CFG2VEC:} Hierarchical Graph Neural Network for Cross-Architectural
                  Software Reverse Engineering},
  booktitle    = {45th {IEEE/ACM} International Conference on Software Engineering:
                  Software Engineering in Practice, SEIP@ICSE 2023, Melbourne, Australia,
                  May 14-20, 2023},
  pages        = {281--291},
  publisher    = {{IEEE}},
  year         = {2023},
  url          = {https://doi.org/10.1109/ICSE-SEIP58684.2023.00031},
  doi          = {10.1109/ICSE-SEIP58684.2023.00031},
  bibsource    = {dblp computer science bibliography, https://dblp.org}
}

@inproceedings{DBLP:conf/icsm/ShangCCZHYLZY24,
  author       = {Xiuwei Shang and
                  Shaoyin Cheng and
                  Guoqiang Chen and
                  Yanming Zhang and
                  Li Hu and
                  Xiao Yu and
                  Gangyang Li and
                  Weiming Zhang and
                  Nenghai Yu},
  title        = {How Far Have We Gone in Binary Code Understanding Using Large Language
                  Models},
  booktitle    = {{IEEE} International Conference on Software Maintenance and Evolution,
                  {ICSME} 2024, Flagstaff, AZ, USA, October 6-11, 2024},
  pages        = {1--12},
  publisher    = {{IEEE}},
  year         = {2024},
  url          = {https://doi.org/10.1109/ICSME58944.2024.00012},
  doi          = {10.1109/ICSME58944.2024.00012},
  bibsource    = {dblp computer science bibliography, https://dblp.org}
}

@inproceedings{DBLP:conf/ccs/FengZXCTY16,
  author       = {Qian Feng and
                  Rundong Zhou and
                  Chengcheng Xu and
                  Yao Cheng and
                  Brian Testa and
                  Heng Yin},
  editor       = {Edgar R. Weippl and
                  Stefan Katzenbeisser and
                  Christopher Kruegel and
                  Andrew C. Myers and
                  Shai Halevi},
  title        = {Scalable Graph-based Bug Search for Firmware Images},
  booktitle    = {Proceedings of the 2016 {ACM} {SIGSAC} Conference on Computer and
                  Communications Security, Vienna, Austria, October 24-28, 2016},
  pages        = {480--491},
  publisher    = {{ACM}},
  year         = {2016},
  url          = {https://doi.org/10.1145/2976749.2978370},
  doi          = {10.1145/2976749.2978370},
  bibsource    = {dblp computer science bibliography, https://dblp.org}
}

@inproceedings{DBLP:conf/ccs/XuLFYSS17,
  author       = {Xiaojun Xu and
                  Chang Liu and
                  Qian Feng and
                  Heng Yin and
                  Le Song and
                  Dawn Song},
  editor       = {Bhavani Thuraisingham and
                  David Evans and
                  Tal Malkin and
                  Dongyan Xu},
  title        = {Neural Network-based Graph Embedding for Cross-Platform Binary Code
                  Similarity Detection},
  booktitle    = {Proceedings of the 2017 {ACM} {SIGSAC} Conference on Computer and
                  Communications Security, {CCS} 2017, Dallas, TX, USA, October 30 -
                  November 03, 2017},
  pages        = {363--376},
  publisher    = {{ACM}},
  year         = {2017},
  url          = {https://doi.org/10.1145/3133956.3134018},
  doi          = {10.1145/3133956.3134018},
  bibsource    = {dblp computer science bibliography, https://dblp.org}
}

@inproceedings{DBLP:conf/sp/Shoshitaishvili16,
  author       = {Yan Shoshitaishvili and
                  Ruoyu Wang and
                  Christopher Salls and
                  Nick Stephens and
                  Mario Polino and
                  Andrew Dutcher and
                  John Grosen and
                  Siji Feng and
                  Christophe Hauser and
                  Christopher Kr{\"{u}}gel and
                  Giovanni Vigna},
  title        = {{SOK:} (State of) The Art of War: Offensive Techniques in Binary Analysis},
  booktitle    = {{IEEE} Symposium on Security and Privacy, {SP} 2016, San Jose, CA,
                  USA, May 22-26, 2016},
  pages        = {138--157},
  publisher    = {{IEEE} Computer Society},
  year         = {2016},
  url          = {https://doi.org/10.1109/SP.2016.17},
  doi          = {10.1109/SP.2016.17},
  bibsource    = {dblp computer science bibliography, https://dblp.org}
}

@inproceedings{DBLP:conf/dimva/Shirani0D17,
  author       = {Paria Shirani and
                  Lingyu Wang and
                  Mourad Debbabi},
  editor       = {Michalis Polychronakis and
                  Michael Meier},
  title        = {BinShape: Scalable and Robust Binary Library Function Identification
                  Using Function Shape},
  booktitle    = {Detection of Intrusions and Malware, and Vulnerability Assessment
                  - 14th International Conference, {DIMVA} 2017, Bonn, Germany, July
                  6-7, 2017, Proceedings},
  series       = {Lecture Notes in Computer Science},
  volume       = {10327},
  pages        = {301--324},
  publisher    = {Springer},
  year         = {2017},
  url          = {https://doi.org/10.1007/978-3-319-60876-1\_14},
  doi          = {10.1007/978-3-319-60876-1\_14},
  bibsource    = {dblp computer science bibliography, https://dblp.org}
}

@inproceedings{DBLP:conf/ndss/DuanLWY20,
  author       = {Yue Duan and
                  Xuezixiang Li and
                  Jinghan Wang and
                  Heng Yin},
  title        = {DeepBinDiff: Learning Program-Wide Code Representations for Binary
                  Diffing},
  booktitle    = {27th Annual Network and Distributed System Security Symposium, {NDSS}
                  2020, San Diego, California, USA, February 23-26, 2020},
  publisher    = {The Internet Society},
  year         = {2020},
  url          = {https://www.ndss-symposium.org/ndss-paper/deepbindiff-learning-program-wide-code-representations-for-binary-diffing/},
  bibsource    = {dblp computer science bibliography, https://dblp.org}
}

@inproceedings{DBLP:conf/msr/TangWZHLZ22,
  author       = {Wei Tang and
                  Yanlin Wang and
                  Hongyu Zhang and
                  Shi Han and
                  Ping Luo and
                  Dongmei Zhang},
  title        = {LibDB: An Effective and Efficient Framework for Detecting Third-Party
                  Libraries in Binaries},
  booktitle    = {19th {IEEE/ACM} International Conference on Mining Software Repositories,
                  {MSR} 2022, Pittsburgh, PA, USA, May 23-24, 2022},
  pages        = {423--434},
  publisher    = {{ACM}},
  year         = {2022},
  url          = {https://doi.org/10.1145/3524842.3528442},
  doi          = {10.1145/3524842.3528442},
  bibsource    = {dblp computer science bibliography, https://dblp.org}
}

@article{DBLP:journals/fgcs/CarrilloMondejarR25,
  author       = {Javier Carrillo Mond{\'{e}}jar and
                  Ricardo J. Rodr{\'{\i}}guez},
  title        = {Identifying runtime libraries in statically linked linux binaries},
  journal      = {Future Gener. Comput. Syst.},
  volume       = {164},
  pages        = {107602},
  year         = {2025},
  url          = {https://doi.org/10.1016/j.future.2024.107602},
  doi          = {10.1016/J.FUTURE.2024.107602},
  bibsource    = {dblp computer science bibliography, https://dblp.org}
}

@article{DBLP:journals/corr/abs-2401-00422,
  author       = {Dehua Peng and
                  Zhipeng Gui and
                  Huayi Wu},
  title        = {Interpreting the Curse of Dimensionality from Distance Concentration
                  and Manifold Effect},
  journal      = {CoRR},
  volume       = {abs/2401.00422},
  year         = {2024},
  url          = {https://doi.org/10.48550/arXiv.2401.00422},
  doi          = {10.48550/ARXIV.2401.00422},
  eprinttype    = {arXiv},
  eprint       = {2401.00422},
  bibsource    = {dblp computer science bibliography, https://dblp.org}
}

@book{zaki2020data,
  title={Data mining and machine learning: fundamental concepts and algorithms},
  author={Zaki, Mohammed J and Meira, Wagner},
  volume={2},
  year={2020},
  publisher={Cambridge University Press, Cambridge}
}

@misc{hexrays_flirt,
  title        = {IDA F.L.I.R.T. Technology},
  author       = {Hex-Rays},
  year         = {2025},
  howpublished = {\url{https://www.hex-rays.com/products/ida/tech/flirt/in_depth.shtml}},
}

@misc{hexrays_idapro,
  author       = {Hex-Rays},
  title        = {IDA Pro},
  year         =  {2025},
  howpublished = {\url{https://docs.hex-rays.com/}},
}

@misc{ghidra_bsim,
  title        = {Ghidra BSim: Behavioral Similarity},
  author       = {{National Security Agency}},
  year         = {2025},
  howpublished = {\url{https://ghidra.re/ghidra_docs/GhidraClass/BSim/BSimTutorial_Intro.html}},
}

@misc{ghidra,
  author       = {{National Security Agency}},
  title        = {Ghidra Software Reverse Engineering Framework},
  year         = {2025},
  howpublished = {\url{https://ghidra-sre.org/}},
}

@incollection{DBLP:books/daglib/p/Kuhn10,
  author       = {Harold W. Kuhn},
  editor       = {Michael J{\"{u}}nger and
                  Thomas M. Liebling and
                  Denis Naddef and
                  George L. Nemhauser and
                  William R. Pulleyblank and
                  Gerhard Reinelt and
                  Giovanni Rinaldi and
                  Laurence A. Wolsey},
  title        = {The Hungarian Method for the Assignment Problem},
  booktitle    = {50 Years of Integer Programming 1958-2008 - From the Early Years to
                  the State-of-the-Art},
  pages        = {29--47},
  publisher    = {Springer},
  year         = {2010},
  url          = {https://doi.org/10.1007/978-3-540-68279-0\_2},
  doi          = {10.1007/978-3-540-68279-0\_2},
  bibsource    = {dblp computer science bibliography, https://dblp.org}
}

@misc{objdump,
    author = {GNU},
    title = {Index of /gnu/binutils},
    year = {2025},
    howpublished = {\url{https://www.gnu.org/software/binutils/}}
}

@misc{diffutils,
    author = {GNU},
    title = {Index of /gnu/diffutils},
    year = {2025},
    howpublished = {\url{https://www.gnu.org/software/diffutils/}}
}

@misc{findutils,
    author = {GNU},
    title = {Index of /gnu/findutils},
    year = {2025},
    howpublished = {\url{https://www.gnu.org/software/findutils/}}
}

@misc{libc,
    author = {GNU},
    title = {Index of /gnu/libc},
    year = {2025},
    howpublished = {\url{https://www.gnu.org/software/libc/}}
}

@misc{openssh,
    title        = {OpenSSH},
    author       = {{OpenBSD Project}},
    year         = {2025},
    howpublished = {\url{https://www.openssh.org/}}
}

@misc{openssl,
    title        = {OpenSSL},
    author       = {{OpenSSL Software Foundation}},
    year         = {2025},
    howpublished = {\url{https://www.openssl.org/}},
}

@article{DBLP:journals/x/Turing37,
  author       = {Alan M. Turing},
  title        = {On computable numbers, with an application to the Entscheidungsproblem},
  journal      = {Proc. London Math. Soc.},
  volume       = {s2-42},
  number       = {1},
  pages        = {230--265},
  year         = {1937},
  url          = {https://doi.org/10.1112/plms/s2-42.1.230},
  doi          = {10.1112/PLMS/S2-42.1.230},
  urn          = {urn:nbn:de:hbz:6:1-85171},
  bibsource    = {dblp computer science bibliography, https://dblp.org}
}

@article{DBLP:journals/di/AlrabaeeSWD15,
  author       = {Saed Alrabaee and
                  Paria Shirani and
                  Lingyu Wang and
                  Mourad Debbabi},
  title        = {{SIGMA:} {A} Semantic Integrated Graph Matching Approach for identifying
                  reused functions in binary code},
  journal      = {Digit. Investig.},
  volume       = {12 Supplement 1},
  pages        = {S61--S71},
  year         = {2015},
  url          = {https://doi.org/10.1016/j.diin.2015.01.011},
  doi          = {10.1016/J.DIIN.2015.01.011},
  bibsource    = {dblp computer science bibliography, https://dblp.org}
}

@article{DBLP:journals/di/Alrabaee0D16,
  author       = {Saed Alrabaee and
                  Lingyu Wang and
                  Mourad Debbabi},
  title        = {\emph{BinGold}: Towards robust binary analysis by extracting the semantics
                  of binary code as semantic flow graphs (SFGs)},
  journal      = {Digit. Investig.},
  volume       = {18 Supplement},
  pages        = {S11--S22},
  year         = {2016},
  url          = {https://doi.org/10.1016/j.diin.2016.04.002},
  doi          = {10.1016/J.DIIN.2016.04.002},
  bibsource    = {dblp computer science bibliography, https://dblp.org}
}

@inproceedings{DBLP:conf/dimva/Flake04,
  author       = {Halvar Flake},
  editor       = {Ulrich Flegel and
                  Michael Meier},
  title        = {Structural Comparison of Executable Objects},
  booktitle    = {Detection of Intrusions and Malware {\&} Vulnerability Assessment,
                  {GI} {SIG} {SIDAR} Workshop, {DIMVA} 2004, Dortmund, Germany, July
                  6-7, 2004, Proceedings},
  series       = {{LNI}},
  volume       = {{P-46}},
  pages        = {161--173},
  publisher    = {{GI}},
  year         = {2004},
  url          = {https://dl.gi.de/handle/20.500.12116/29199},
  bibsource    = {dblp computer science bibliography, https://dblp.org}
}

@article{DBLP:journals/di/FarhadiFFCPD15,
  author       = {Mohammad Reza Farhadi and
                  Benjamin C. M. Fung and
                  Yin Bun Fung and
                  Philippe Charland and
                  Stere Preda and
                  Mourad Debbabi},
  title        = {Scalable code clone search for malware analysis},
  journal      = {Digit. Investig.},
  volume       = {15},
  pages        = {46--60},
  year         = {2015},
  url          = {https://doi.org/10.1016/j.diin.2015.06.001},
  doi          = {10.1016/J.DIIN.2015.06.001},
  bibsource    = {dblp computer science bibliography, https://dblp.org}
}

@inproceedings{DBLP:conf/ccs/HuangYD17,
  author       = {He Huang and
                  Amr M. Youssef and
                  Mourad Debbabi},
  editor       = {Ramesh Karri and
                  Ozgur Sinanoglu and
                  Ahmad{-}Reza Sadeghi and
                  Xun Yi},
  title        = {BinSequence: Fast, Accurate and Scalable Binary Code Reuse Detection},
  booktitle    = {Proceedings of the 2017 {ACM} on Asia Conference on Computer and Communications
                  Security, AsiaCCS 2017, Abu Dhabi, United Arab Emirates, April 2-6,
                  2017},
  pages        = {155--166},
  publisher    = {{ACM}},
  year         = {2017},
  url          = {https://doi.org/10.1145/3052973.3052974},
  doi          = {10.1145/3052973.3052974},
  bibsource    = {dblp computer science bibliography, https://dblp.org}
}

@inproceedings{DBLP:conf/pldi/DavidPY16,
  author       = {Yaniv David and
                  Nimrod Partush and
                  Eran Yahav},
  editor       = {Chandra Krintz and
                  Emery D. Berger},
  title        = {Statistical similarity of binaries},
  booktitle    = {Proceedings of the 37th {ACM} {SIGPLAN} Conference on Programming
                  Language Design and Implementation, {PLDI} 2016, Santa Barbara, CA,
                  USA, June 13-17, 2016},
  pages        = {266--280},
  publisher    = {{ACM}},
  year         = {2016},
  url          = {https://doi.org/10.1145/2908080.2908126},
  doi          = {10.1145/2908080.2908126},
  bibsource    = {dblp computer science bibliography, https://dblp.org}
}

@inproceedings{DBLP:conf/pldi/DavidY14,
  author       = {Yaniv David and
                  Eran Yahav},
  editor       = {Michael F. P. O'Boyle and
                  Keshav Pingali},
  title        = {Tracelet-based code search in executables},
  booktitle    = {{ACM} {SIGPLAN} Conference on Programming Language Design and Implementation,
                  {PLDI} '14, Edinburgh, United Kingdom - June 09 - 11, 2014},
  pages        = {349--360},
  publisher    = {{ACM}},
  year         = {2014},
  url          = {https://doi.org/10.1145/2594291.2594343},
  doi          = {10.1145/2594291.2594343},
  bibsource    = {dblp computer science bibliography, https://dblp.org}
}

@article{DBLP:journals/corr/abs-2312-09601,
  author       = {Xin Jin and
                  Jonathan Larson and
                  Weiwei Yang and
                  Zhiqiang Lin},
  title        = {Binary Code Summarization: Benchmarking ChatGPT/GPT-4 and Other Large
                  Language Models},
  journal      = {CoRR},
  volume       = {abs/2312.09601},
  year         = {2023},
  url          = {https://doi.org/10.48550/arXiv.2312.09601},
  doi          = {10.48550/ARXIV.2312.09601},
  eprinttype    = {arXiv},
  eprint       = {2312.09601},
  bibsource    = {dblp computer science bibliography, https://dblp.org}
}

@inproceedings{DBLP:conf/ndss/EschweilerYG16,
  author       = {Sebastian Eschweiler and
                  Khaled Yakdan and
                  Elmar Gerhards{-}Padilla},
  title        = {discovRE: Efficient Cross-Architecture Identification of Bugs in Binary
                  Code},
  booktitle    = {23rd Annual Network and Distributed System Security Symposium, {NDSS}
                  2016, San Diego, California, USA, February 21-24, 2016},
  publisher    = {The Internet Society},
  year         = {2016},
  url          = {http://wp.internetsociety.org/ndss/wp-content/uploads/sites/25/2017/09/discovre-efficient-cross-architecture-identification-bugs-binary-code.pdf},
  bibsource    = {dblp computer science bibliography, https://dblp.org}
}

@inproceedings{DBLP:conf/sp/PewnyGGRH15,
  author       = {Jannik Pewny and
                  Behrad Garmany and
                  Robert Gawlik and
                  Christian Rossow and
                  Thorsten Holz},
  title        = {Cross-Architecture Bug Search in Binary Executables},
  booktitle    = {2015 {IEEE} Symposium on Security and Privacy, {SP} 2015, San Jose,
                  CA, USA, May 17-21, 2015},
  pages        = {709--724},
  publisher    = {{IEEE} Computer Society},
  year         = {2015},
  url          = {https://doi.org/10.1109/SP.2015.49},
  doi          = {10.1109/SP.2015.49},
  bibsource    = {dblp computer science bibliography, https://dblp.org}
}

@inproceedings{DBLP:conf/sp/VeenGCPCRBHAG16,
  author       = {Victor van der Veen and
                  Enes G{\"{o}}ktas and
                  Moritz Contag and
                  Andre Pawlowski and
                  Xi Chen and
                  Sanjay Rawat and
                  Herbert Bos and
                  Thorsten Holz and
                  Elias Athanasopoulos and
                  Cristiano Giuffrida},
  title        = {A Tough Call: Mitigating Advanced Code-Reuse Attacks at the Binary
                  Level},
  booktitle    = {{IEEE} Symposium on Security and Privacy, {SP} 2016, San Jose, CA,
                  USA, May 22-26, 2016},
  pages        = {934--953},
  publisher    = {{IEEE} Computer Society},
  year         = {2016},
  url          = {https://doi.org/10.1109/SP.2016.60},
  doi          = {10.1109/SP.2016.60},
  bibsource    = {dblp computer science bibliography, https://dblp.org}
}

@inproceedings{DBLP:conf/sigsoft/ChandramohanXXL16,
  author       = {Mahinthan Chandramohan and
                  Yinxing Xue and
                  Zhengzi Xu and
                  Yang Liu and
                  Chia Yuan Cho and
                  Hee Beng Kuan Tan},
  editor       = {Thomas Zimmermann and
                  Jane Cleland{-}Huang and
                  Zhendong Su},
  title        = {BinGo: cross-architecture cross-OS binary search},
  booktitle    = {Proceedings of the 24th {ACM} {SIGSOFT} International Symposium on
                  Foundations of Software Engineering, {FSE} 2016, Seattle, WA, USA,
                  November 13-18, 2016},
  pages        = {678--689},
  publisher    = {{ACM}},
  year         = {2016},
  url          = {https://doi.org/10.1145/2950290.2950350},
  doi          = {10.1145/2950290.2950350},
  bibsource    = {dblp computer science bibliography, https://dblp.org}
}

@inproceedings{DBLP:conf/acsac/CovaFBV06,
  author       = {Marco Cova and
                  Viktoria Felmetsger and
                  Greg Banks and
                  Giovanni Vigna},
  title        = {Static Detection of Vulnerabilities in x86 Executables},
  booktitle    = {22nd Annual Computer Security Applications Conference {(ACSAC} 2006),
                  11-15 December 2006, Miami Beach, Florida, {USA}},
  pages        = {269--278},
  publisher    = {{IEEE} Computer Society},
  year         = {2006},
  url          = {https://doi.org/10.1109/ACSAC.2006.50},
  doi          = {10.1109/ACSAC.2006.50},
  bibsource    = {dblp computer science bibliography, https://dblp.org}
}

@inproceedings{DBLP:conf/iwpc/HuZLG17,
  author       = {Yikun Hu and
                  Yuanyuan Zhang and
                  Juanru Li and
                  Dawu Gu},
  editor       = {Giuseppe Scanniello and
                  David Lo and
                  Alexander Serebrenik},
  title        = {Binary code clone detection across architectures and compiling configurations},
  booktitle    = {Proceedings of the 25th International Conference on Program Comprehension,
                  {ICPC} 2017, Buenos Aires, Argentina, May 22-23, 2017},
  pages        = {88--98},
  publisher    = {{IEEE} Computer Society},
  year         = {2017},
  url          = {https://doi.org/10.1109/ICPC.2017.22},
  doi          = {10.1109/ICPC.2017.22},
  bibsource    = {dblp computer science bibliography, https://dblp.org}
}

@inproceedings{DBLP:conf/ndss/LiZXO0WDZ18,
  author       = {Zhen Li and
                  Deqing Zou and
                  Shouhuai Xu and
                  Xinyu Ou and
                  Hai Jin and
                  Sujuan Wang and
                  Zhijun Deng and
                  Yuyi Zhong},
  title        = {VulDeePecker: {A} Deep Learning-Based System for Vulnerability Detection},
  booktitle    = {25th Annual Network and Distributed System Security Symposium, {NDSS}
                  2018, San Diego, California, USA, February 18-21, 2018},
  publisher    = {The Internet Society},
  year         = {2018},
  url          = {https://www.ndss-symposium.org/wp-content/uploads/2018/02/ndss2018\_03A-2\_Li\_paper.pdf},
  bibsource    = {dblp computer science bibliography, https://dblp.org}
}

@article{DBLP:journals/nle/Church17,
  author       = {Kenneth Ward Church},
  title        = {Word2Vec},
  journal      = {Nat. Lang. Eng.},
  volume       = {23},
  number       = {1},
  pages        = {155--162},
  year         = {2017},
  url          = {https://doi.org/10.1017/S1351324916000334},
  doi          = {10.1017/S1351324916000334},
  bibsource    = {dblp computer science bibliography, https://dblp.org}
}

@incollection{DBLP:books/sp/21/Chicco21,
  author       = {Davide Chicco},
  editor       = {Hugh M. Cartwright},
  title        = {Siamese Neural Networks: An Overview},
  booktitle    = {Artificial Neural Networks - Third Edition},
  series       = {Methods in Molecular Biology},
  volume       = {2190},
  pages        = {73--94},
  publisher    = {Springer},
  year         = {2021},
  url          = {https://doi.org/10.1007/978-1-0716-0826-5\_3},
  doi          = {10.1007/978-1-0716-0826-5\_3},
  bibsource    = {dblp computer science bibliography, https://dblp.org}
}

@article{DBLP:journals/corr/abs-1901-00596,
  author       = {Zonghan Wu and
                  Shirui Pan and
                  Fengwen Chen and
                  Guodong Long and
                  Chengqi Zhang and
                  Philip S. Yu},
  title        = {A Comprehensive Survey on Graph Neural Networks},
  journal      = {CoRR},
  volume       = {abs/1901.00596},
  year         = {2019},
  url          = {http://arxiv.org/abs/1901.00596},
  eprinttype    = {arXiv},
  eprint       = {1901.00596},
  bibsource    = {dblp computer science bibliography, https://dblp.org}
}

@article{DBLP:journals/compsec/BinosiPCZ23,
  author       = {Lorenzo Binosi and
                  Mario Polino and
                  Michele Carminati and
                  Stefano Zanero},
  title        = {{BINO:} Automatic recognition of inline binary functions from template
                  classes},
  journal      = {Comput. Secur.},
  volume       = {132},
  pages        = {103312},
  year         = {2023},
  url          = {https://doi.org/10.1016/j.cose.2023.103312},
  doi          = {10.1016/J.COSE.2023.103312},
  bibsource    = {dblp computer science bibliography, https://dblp.org}
}

@article{dall2025highliner,
  title={Highliner: Enhancing Binary Analysis through NLP-Based Instruction-Level Detection of C++ Inline Functions},
  author={Dall'Aglio, Lorenzo and Binosi, Lorenzo and Carminati, Michele and Zanero, Stefano and Polino, Mario},
  journal={ACM Transactions on Privacy and Security},
  volume={28},
  number={4},
  pages={1--22},
  year={2025},
  publisher={ACM New York, NY}
}

@inproceedings{DBLP:conf/ijcai/ShangCCWHL0Y25,
  author       = {Xiuwei Shang and
                  Guoqiang Chen and
                  Shaoyin Cheng and
                  Benlong Wu and
                  Li Hu and
                  Gangyang Li and
                  Weiming Zhang and
                  Nenghai Yu},
  title        = {BinMetric: {A} Comprehensive Binary Code Analysis Benchmark for Large
                  Language Models},
  booktitle    = {Proceedings of the Thirty-Fourth International Joint Conference on
                  Artificial Intelligence, {IJCAI} 2025, Montreal, Canada, August 16-22,
                  2025},
  pages        = {7715--7723},
  publisher    = {ijcai.org},
  year         = {2025},
  url          = {https://doi.org/10.24963/ijcai.2025/858},
  doi          = {10.24963/IJCAI.2025/858},
  bibsource    = {dblp computer science bibliography, https://dblp.org}
}

@inproceedings{DBLP:conf/uss/MarcelliGUFMB22,
  author       = {Andrea Marcelli and
                  Mariano Graziano and
                  Xabier Ugarte{-}Pedrero and
                  Yanick Fratantonio and
                  Mohamad Mansouri and
                  Davide Balzarotti},
  editor       = {Kevin R. B. Butler and
                  Kurt Thomas},
  title        = {How Machine Learning Is Solving the Binary Function Similarity Problem},
  booktitle    = {31st {USENIX} Security Symposium, {USENIX} Security 2022, Boston,
                  MA, USA, August 10-12, 2022},
  pages        = {2099--2116},
  publisher    = {{USENIX} Association},
  year         = {2022},
  url          = {https://www.usenix.org/conference/usenixsecurity22/presentation/marcelli},
  bibsource    = {dblp computer science bibliography, https://dblp.org}
}

@inproceedings{DBLP:conf/pldi/RenHMLL21,
  author       = {Xiaolei Ren and
                  Michael Ho and
                  Jiang Ming and
                  Yu Lei and
                  Li Li},
  editor       = {Stephen N. Freund and
                  Eran Yahav},
  title        = {Unleashing the hidden power of compiler optimization on binary code
                  difference: an empirical study},
  booktitle    = {{PLDI} '21: 42nd {ACM} {SIGPLAN} International Conference on Programming
                  Language Design and Implementation, Virtual Event, Canada, June 20-25,
                  2021},
  pages        = {142--157},
  publisher    = {{ACM}},
  year         = {2021},
  url          = {https://doi.org/10.1145/3453483.3454035},
  doi          = {10.1145/3453483.3454035},
  bibsource    = {dblp computer science bibliography, https://dblp.org}
}

@misc{CLangugageLibrary,
    author = {C Language Library},
    title = {Index of C Language Library},
    howpublished = {\url{https://cplusplus.com/reference/clibrary/}}
}

@inproceedings{DBLP:conf/nips/MikolovSCCD13,
  author       = {Tom{\'{a}}s Mikolov and
                  Ilya Sutskever and
                  Kai Chen and
                  Gregory S. Corrado and
                  Jeffrey Dean},
  editor       = {Christopher J. C. Burges and
                  L{\'{e}}on Bottou and
                  Zoubin Ghahramani and
                  Kilian Q. Weinberger},
  title        = {Distributed Representations of Words and Phrases and their Compositionality},
  booktitle    = {Advances in Neural Information Processing Systems 26: 27th Annual
                  Conference on Neural Information Processing Systems 2013. Proceedings
                  of a meeting held December 5-8, 2013, Lake Tahoe, Nevada, United States},
  pages        = {3111--3119},
  year         = {2013},
  url          = {https://proceedings.neurips.cc/paper/2013/hash/9aa42b31882ec039965f3c4923ce901b-Abstract.html},
  bibsource    = {dblp computer science bibliography, https://dblp.org}
}

@article{DBLP:journals/jss/ZouZZWSF25,
  author       = {Yayi Zou and
                  Yixiang Zhang and
                  Guanghao Zhao and
                  Yueming Wu and
                  Shuhao Shen and
                  Cai Fu},
  title        = {BinCoFer: Three-stage purification for effective {C/C++} binary third-party
                  library detection},
  journal      = {J. Syst. Softw.},
  volume       = {229},
  pages        = {112480},
  year         = {2025},
  url          = {https://doi.org/10.1016/j.jss.2025.112480},
  doi          = {10.1016/J.JSS.2025.112480},
  bibsource    = {dblp computer science bibliography, https://dblp.org}
}

@inproceedings{DBLP:conf/issta/WangQKZG0ZZ22,
  author       = {Hao Wang and
                  Wenjie Qu and
                  Gilad Katz and
                  Wenyu Zhu and
                  Zeyu Gao and
                  Han Qiu and
                  Jianwei Zhuge and
                  Chao Zhang},
  editor       = {Sukyoung Ryu and
                  Yannis Smaragdakis},
  title        = {jTrans: jump-aware transformer for binary code similarity detection},
  booktitle    = {{ISSTA} '22: 31st {ACM} {SIGSOFT} International Symposium on Software
                  Testing and Analysis, Virtual Event, South Korea, July 18 - 22, 2022},
  pages        = {1--13},
  publisher    = {{ACM}},
  year         = {2022},
  url          = {https://doi.org/10.1145/3533767.3534367},
  doi          = {10.1145/3533767.3534367},
  bibsource    = {dblp computer science bibliography, https://dblp.org}
}

@inproceedings{DBLP:conf/uss/HeLW0G0JWX24,
  author       = {Haojie He and
                  Xingwei Lin and
                  Ziang Weng and
                  Ruijie Zhao and
                  Shuitao Gan and
                  Libo Chen and
                  Yuede Ji and
                  Jiashui Wang and
                  Zhi Xue},
  editor       = {Davide Balzarotti and
                  Wenyuan Xu},
  title        = {Code is not Natural Language: Unlock the Power of Semantics-Oriented
                  Graph Representation for Binary Code Similarity Detection},
  booktitle    = {33rd {USENIX} Security Symposium, {USENIX} Security 2024, Philadelphia,
                  PA, USA, August 14-16, 2024},
  publisher    = {{USENIX} Association},
  year         = {2024},
  url          = {https://www.usenix.org/conference/usenixsecurity24/presentation/he-haojie},
  bibsource    = {dblp computer science bibliography, https://dblp.org}
}

@inproceedings{DBLP:conf/ndss/Wang0ZLDYQ25,
  author       = {Yongpan Wang and
                  Hong Li and
                  Xiaojie Zhu and
                  Siyuan Li and
                  Chaopeng Dong and
                  Shouguo Yang and
                  Kangyuan Qin},
  title        = {BinEnhance: An Enhancement Framework Based on External Environment
                  Semantics for Binary Code Search},
  booktitle    = {32nd Annual Network and Distributed System Security Symposium, {NDSS}
                  2025, San Diego, California, USA, February 24-28, 2025},
  publisher    = {The Internet Society},
  year         = {2025},
  url          = {https://www.ndss-symposium.org/ndss-paper/binenhance-an-enhancement-framework-based-on-external-environment-semantics-for-binary-code-search/},
  bibsource    = {dblp computer science bibliography, https://dblp.org}
}

@inproceedings{DBLP:conf/icse/JiangAH0NWZ24,
  author       = {Ling Jiang and
                  Junwen An and
                  Huihui Huang and
                  Qiyi Tang and
                  Sen Nie and
                  Shi Wu and
                  Yuqun Zhang},
  title        = {BinaryAI: Binary Software Composition Analysis via Intelligent Binary
                  Source Code Matching},
  booktitle    = {Proceedings of the 46th {IEEE/ACM} International Conference on Software
                  Engineering, {ICSE} 2024, Lisbon, Portugal, April 14-20, 2024},
  pages        = {224:1--224:13},
  publisher    = {{ACM}},
  year         = {2024},
  url          = {https://doi.org/10.1145/3597503.3639100},
  doi          = {10.1145/3597503.3639100},
  bibsource    = {dblp computer science bibliography, https://dblp.org}
}

@inproceedings{DBLP:conf/trustcom/AlrabaeeCQK21,
  author       = {Saed Alrabaee and
                  Kim{-}Kwang Raymond Choo and
                  Mohammad Qbea'h and
                  Mahmoud Khasawneh},
  title        = {BinDeep: Binary to Source Code Matching Using Deep Learning},
  booktitle    = {20th {IEEE} International Conference on Trust, Security and Privacy
                  in Computing and Communications, TrustCom 2021, Shenyang, China, October
                  20-22, 2021},
  pages        = {1100--1107},
  publisher    = {{IEEE}},
  year         = {2021},
  url          = {https://doi.org/10.1109/TrustCom53373.2021.00150},
  doi          = {10.1109/TRUSTCOM53373.2021.00150},
  bibsource    = {dblp computer science bibliography, https://dblp.org}
}

@article{DBLP:journals/compsec/ChangYDMWWCFY26,
  author       = {Shengjia Chang and
                  Shouguo Yang and
                  Xiao Deng and
                  Qi Meng and
                  Dan Wang and
                  Bin Wang and
                  Baojiang Cui and
                  Shaocong Feng and
                  Haoran Yu},
  title        = {DeRed: Enhancing third-party library detection in binaries via deceptive
                  reuse mitigation},
  journal      = {Comput. Secur.},
  volume       = {164},
  pages        = {104844},
  year         = {2026},
  url          = {https://doi.org/10.1016/j.cose.2026.104844},
  doi          = {10.1016/J.COSE.2026.104844},
  bibsource    = {dblp computer science bibliography, https://dblp.org}
}

@article{10.1145/3832125,
author = {Liu, Chengyue and Xu, Zhengzi and Zhang, Lyuye and Wu, Jiahui and Li, Kaixuan and Liu, Yang},
title = {Beyond Similarity Scores: Evidence-Based Third-Party Library Detection for C/C++ Binaries},
year = {2026},
issue_date = {October 2026},
publisher = {Association for Computing Machinery},
address = {New York, NY, USA},
volume = {3},
number = {ISSTA},
url = {https://doi.org/10.1145/3832125},
doi = {10.1145/3832125},
journal = {Proc. ACM Softw. Eng.},
month = oct,
articleno = {ISSTA034},
numpages = {22}
}

@article{DBLP:journals/pacmse/LiuXLWQLXXL26,
  author       = {Chengyue Liu and
                  Zhengzi Xu and
                  Kaixuan Li and
                  Jiahui Wu and
                  Sihao Qiu and
                  Siyuan Li and
                  Siyang Xiong and
                  Yang Xiao and
                  Yang Liu},
  title        = {Understanding the Limitations of {C/C++} Binary Third-Party Library
                  Detection Tool: An Empirical Study at Scale},
  journal      = {Proc. {ACM} Softw. Eng.},
  volume       = {3},
  number       = {{FSE}},
  pages        = {1981--2002},
  year         = {2026},
  url          = {https://doi.org/10.1145/3808096},
  doi          = {10.1145/3808096},
  bibsource    = {dblp computer science bibliography, https://dblp.org}
}

@misc{asm2vec_pytorch,
  author       = {{oalieno}},
  title        = {asm2vec-pytorch: Unofficial PyTorch Implementation of Asm2Vec},
  howpublished = {\url{https://github.com/oalieno/asm2vec-pytorch}},
  note         = {Accessed: 2026-11-20},
}
